\documentclass{aa}  

\usepackage{graphicx}
\usepackage{txfonts}
\usepackage{lipsum}
\usepackage{subcaption}         % necessary for continued figures, example in section 3
\usepackage{lscape}             % to rotate a single page table, example in appendix.
\usepackage{placeins}           % useful with \FloatBarrier, to keep 
\usepackage{subcaption}
\usepackage{natbib,twoopt}
\usepackage[hyphenbreaks]{breakurl}
\usepackage[breaklinks]{hyperref}
\bibpunct{(}{)}{;}{a}{}{,} % natbib format for A&A and ApJ
\usepackage{orcidlink}
\usepackage{physics}
\usepackage{bm}

\def\gaia{\textit{Gaia}\xspace}
\def\gdr4{\textit{Gaia}~DR4\xspace}

\def\bp{\ensuremath{G_{\rm BP}}\xspace}
\def\rp{\ensuremath{G_{\rm RP}}\xspace}
\def\ebpminrp{\ensuremath{E_{\rm BP-RP}}\xspace}
\def\ag{\ensuremath{A_{\rm G}}\xspace}
\def\mg{\ensuremath{M_{\rm G}}\xspace}

\newcommand{\bzero}{\ensuremath{\mathbf{0}}}

\newcommand{\bepsilon}{\ensuremath{\boldsymbol{\epsilon}}}
\newcommand{\bmu}{\ensuremath{\boldsymbol{\mu}}}
\newcommand{\bpsi}{\ensuremath{\boldsymbol{\psi}}}
\newcommand{\bc}{\ensuremath{\mathbf{c}}}
\newcommand{\bt}{\ensuremath{\mathbf{t}}}
\newcommand{\bw}{\ensuremath{\mathbf{w}}}
\newcommand{\bx}{\ensuremath{\mathbf{x}}}
\newcommand{\by}{\ensuremath{\mathbf{y}}}
\newcommand{\bz}{\ensuremath{\mathbf{z}}}
\newcommand{\bH}{\ensuremath{\mathbf{H}}}
\newcommand{\bI}{\ensuremath{\mathbf{I}}}
\newcommand{\bR}{\ensuremath{\mathbf{R}}}
\newcommand{\bS}{\ensuremath{\mathbf{S}}}

\newcommand{\bcep}{$\beta\,$Cep\xspace}

\NewDocumentCommand{\add}{m g}{% 
    \IfNoValueTF{#2} 
        {\textcolor{orange}{#1}} 
        {\textcolor{orange}{\sout{#1} #2}} 
} 

\NewDocumentCommand{\ok}{m g}{% 
    \IfNoValueTF{#2} {#1} {#2} 
}

\NewDocumentCommand{\nok}{m g}{% 
    \IfNoValueTF{#2} {#1} {\sout{#1} #2} 
}

\begin{document}
\def\figureautorefname{Fig.}
\def\equationautorefname~#1\null{Eq. (#1)\null}

\def\sectionautorefname{Sect.}
\def\subsectionautorefname{Sect.}
\def\subsubsectionautorefname{Sect.}
\def\appendixautorefname{Appendix}
%%%%%%%%%%%%%%%%%%%%%%%%%%%%%%%%%%%%%%%%
% if you use custom commands in your title,
% ensure to check your title when submitting!
%%%%%%%%%%%%%%%%%%%%%%%%%%%%%%%%%%%%%%%%
   \title{Comparing mode excitation predictions with observed distributions of $\beta$\,Cep and SPB pulsations from {\it Gaia\/} Data Release 4}

   %\subtitle{Subtitle}

%%%%%%%%%%%%%%%%%%%%%%%%%%%%%%%%%%%%%%%%
% Please separate each author with the \and command
%
% Use the \corrauth to provide the corresponding
% author address. It will be automatically inserted as 
% footnote in the PDF output.
%
% Please DO NOT include ORCIDs next to author names.
% Instead, please provide an active address for each coauthor:
% it will be automatically extracted by EDPS editorial system, 
% and co-authors will be be able to authenticate their ORCID.
%
% Only authenticated ORCIDs will be taken into account.
% ORCIDs included here will be removed.
%%%%%%%%%%%%%%%%%%%%%%%%%%%%%%%%%%%%%%%%

   \author{Jelle Vandersnickt\inst{1}\corrauth{jelle.vandersnickt@kuleuven.be}      % use \corrauth for the corresponding author
      \and Joris De Ridder\inst{1}
      \and Lo\"ic Fellay\inst{1}
      \and Conny Aerts\inst{1,2,3}
      \and Pablo Huijse\inst{1}
      \and  Noi Shitrit\inst{4}
      \and Mathijs Vanrespaille\inst{1}
      \and Soetkin De Smedt\inst{1}
}

     \institute{Institute of Astronomy, KU Leuven, Celestijnenlaan 200D, 3001, Leuven, Belgium
     \and
    Department of Astrophysics, IMAPP, Radboud University Nijmegen, PO Box 9010, 6500 GL Nijmegen, The Netherlands
    \and
    Max Planck Institute for Astronomy, Königstuhl 17, 69117 Heidelberg, Germany
    \and
    The School of Physics and Astronomy, Tel Aviv University, Tel Aviv 69978, Israel}

   \date{Received September 30, 20XX}

% \abstract{}{}{}{}{}
% 5 {} token are mandatory
 
  \abstract
   {$\beta$\,Cepei ($\beta$\,Cep) and Slowly Pulsating B-type (SPB) stars are O- and B-type main sequence pulsating stars that can show nonradial pulsations.
   These pulsating stars occur at fixed positions in the Hertzsprung-Russell diagram, where the opacity mechanism drives some of their periodic oscillation modes. These regions are designated as instability strips and are predicted from theoretical mode excitation calculations.}
   {We aim to compare large observed populations of $\beta$\,Cep and SPB stars discovered from \textit{Gaia} Data Release (DR) 4 and further analysed from TESS photometry with theoretical distributions of oscillation modes deduced from mode excitation theory.}
   {We investigate the $\beta$\,Cep and SPB populations in the colour-magnitude diagram (CMD) and compare them with theoretically predicted distributions based on the initial mass function and evolutionary stages, accounting for selection biases on distance and brightness of the observed sample stars.}
   {The calculated instability strips capture 81\% of the $\beta\,$Cep and 89\% of the SPB stars in our selected samples. The non-uniform observed distributions of the pulsators across the strips in the CMD cannot be reproduced from the considered theoretical model by incorporating a Salpeter initial mass function and evolutionary time scales, even when correcting for selection biases on brightness and spatial distribution of stars. Our models qualitatively reproduce the dominant mode distribution deduced from \textit{Gaia}\,DR 4 for the observed samples of $\beta$\,Cep and SPB stars. Our study provides observational evidence that the mode excitation density across the strips can in principle be finetuned from the observations. }
   {This paper shows the potential of using sparse \textit{Gaia}\,DR4 time-series and colour data for large populations of nonradial pulsators to improve mode excitation calculations. As the observational samples grow, we can better exploit the detailed properties of $\beta$\,Cep and SPB populations in the Galaxy to probe and improve the input physics of their stellar structure and evolution models. }


   \titlerunning{Mode excitation predictions for B stars confronted with {\it Gaia\/} DR4 data}

   \maketitle

\nolinenumbers
%%%%%%%%%%%%%%%%%%%%%%%%%%%%%%%%%%%%%%%%%%%%%%%%%%%%%%%%%%%%%%
\section{Introduction}

%The excitation of non-radial oscillation modes in main-sequence B-type stars was only understood after proper opacity tables for elements heavier than hydrogen and helium became available in the early 1990s \citep{Moskalik1992,Dziembowski1993-BCEP,Dziembowski1993-SPB,Gautschy1993}. Even if the new opacities differed somewhat between the OPAL \citep{Iglesias1996} and OP \citep{Seaton1994} projects, the increased values compared to older calculations allowed to explain the observed oscillations of B-type stars (B stars) by a heat mechanism (also called $\kappa\,$mechanism) acting in the partial ionisation layers of iron-like elements. These are situated in the temperature regime near $\sim 200$\,kK in the outer radiative envelope of B-type main-sequence stars. The new opacity values  explained naturally why and how  low-order pressure (p) and gravity (g) modes with periods of a couple of hours are excited in $\beta\,$Cephei ($\beta\,$Cep) stars and high-order g~modes with periods of about 0.5 to 3\,d in the  Slowly Pulsating B (SPB) stars.

The $\kappa$-mechanism drives stellar pulsations through a thermodynamic cycle in which opacity variations allow part of the stellar radiative energy to be converted into mechanical work \citep{Cox1968,Cox1974, Gautschy1995, Pamyatnykh1999}. It has long been identified as an excitation mechanism for classical Cepheid pulsations, for which the main driving region is associated with the opacity bump in the He\,\textsc{ii} partial-ionisation zone \citep{Baker1962,Cox1974,Cox1992,Pamyatnykh1999}. In the early 1990s, advances in stellar opacity calculations allowed for the successful application of this mechanism to the excitation of non-radial oscillation modes in main-sequence B-type stars, with driving associated with the partial ionisation of iron-group elements \citep{Moskalik1992,Cox1992,Dziembowski1993-BCEP,Dziembowski1993-SPB,Gautschy1993}. The updated opacities from the OPAL \citep{Iglesias1991,Iglesias1996} and OP \citep{Seaton1994} projects differed in detail, but both predicted higher opacities than earlier calculations in the temperature range associated with the partial ionisation of iron-group elements. The corresponding opacity bump is found at temperatures near $200\,\mathrm{kK}$ in the outer radiative envelopes of main-sequence B-type stars (B stars). Its enhancement in the revised opacity calculations strengthened mode driving and allowed models to predict pulsational instability. Models including these revised opacities could therefore account for the excitation of low-order pressure ($p$) and gravity ($g$) modes with periods of a few hours in $\beta$\,Cephei ($\beta$\,Cep) stars \citep{Lesh1978,Stankov2005}, as well as high-order $g$ modes with periods of approximately $0.5$--$3$\,d in slowly pulsating B (SPB) stars \citep{Smith1977,Waelkens1985,Waelkens1991,DeCat2002}.

%After the initial generation of successful excitation computations for these B stars in the upper main sequence in the Hertzsprung-Russell diagram (HRD), as summarised by \citet{Pamyatnykh1999}, numerous additional instability studies were conducted to fine-tune the initial predictions. These refinements considered changes in the metallicity or chemical mixture adopted in evolutionary models \citep{Miglio2007,Salmon2012,Moravveji2015}, further updates in the opacity tables \citep{Daszynska2009,Moravveji2016}, the inclusion of radiative levitation \citep{Rehm2024},  or consideration of rotational effects that were not included in the first generation of instability computations and the strips resulting from them \citep{Townsend2005a,Townsend2005b,Szweczuk2017}. Moreover, predictions for which types of modes to expect in observations of B stars got extended to evolved blue giants and supergiants \citep{Saio2006,Saio2011,Daszynska2013} and high-degree modes found in spectroscopic time-series data  \citep{Godart2017}. 

Early successful calculations of mode excitation and instability domains for B-type stars on the upper main sequence were summarised by \citet{Pamyatnykh1999}. Subsequent studies have investigated the sensitivity of these predictions to the metallicity and chemical mixture adopted in stellar models \citep{Miglio2007,Salmon2012,Moravveji2015}, as well as to the choice of opacity data and to proposed opacity enhancements \citep{Daszynska2009,Walczak2015,Moravveji2016}. The resulting mode stability depends on the detailed opacity profile around the iron-group bump, including its temperature dependence and its location relative to the layers contributing to pulsational driving and damping \citep{Salmon2012}. The local abundances of iron-group elements in the driving region can also evolve through radiative levitation, while macroscopic mixing can partly counteract this redistribution. Predictions of mode excitation therefore depend on the adopted treatment of both microscopic diffusion and mixing in the radiative envelope \citep{Rehm2024}.
Rotation introduces an additional dependence of mode stability and the resulting instability domains on the stellar properties and the approximations adopted in the pulsation calculations \citep{Townsend2005a,Townsend2005b,Szweczuk2017}. For example, couplings between gravity modes that are neglected in the traditional approximation of rotation can modify the stability of individual modes \citep{Aprilia2011}. In parallel, pulsational stability analyses have been extended to evolved massive stars,
including blue giants and supergiants \citep{Saio2006,Saio2011,Daszynska2013}, and to high-degree non-radial modes \citep{Godart2017}.

%Despite more than three decades of major progress, mode excitation predictions still fall short in explaining all the observed modes in B-type stars, both for the classes of the $\beta\,$Cep stars and for the SPB stars  \citep[e.g.,][]{Handler2006,Daszynska2010,Moravveji2015,Burssens2020}. This  became particularly evident since the era of space asteroseismology, where samples of confirmed pulsators increased tremendously \citep[see][for a historical perspective of that new field of astrophysics] {Aerts2021}. Despite this, deducing proper samples of $\beta$\,Cep and SPB stars with high purity remains a challenge because various types of variability, including rotational modulation, binarity, Be phenomena, etc., overlap in that part of the Hertzsprung-Russell diagram \citep[HRD,][for a review]{Kurtz2022}.
Despite this increasing theoretical progress, comparisons with observations have revealed discrepancies between
observed pulsations and theoretical predictions of mode excitation for some well-studied $\beta$~Cephei and SPB stars \citep[e.g.,][]{Handler2006,Daszynska2010,Moravveji2015}. In particular, a model that reproduces the observed mode frequencies does not necessarily predict that all the corresponding modes are unstable. Space photometry has provided more detailed frequency spectra and expanded the samples of candidate and confirmed pulsators, enabling more stringent tests of these predictions \citep[see][for a historical perspective]{Aerts2021}. At the same time, constructing reliably classified samples of $\beta$~Cephei and SPB stars remains challenging. Stars in this region of the Hertzsprung--Russell diagram (HRD) may exhibit rotational modulation, variability associated with binarity, or circumstellar disc variability in addition to pulsations, complicating the interpretation of their observed variability \citep{Burssens2020,Kurtz2022}.

In this paper, we assess the agreement between theoretical predictions of mode instability and the observed distributions of $\beta$~Cep and SPB stars using data from the \textit{Gaia} mission \citep{Brown2016}, in particular its Data Release\,4 \citep[DR4;][]{Brown2026}, complemented by light curves from the Transiting Exoplanet Survey Satellite \citep[TESS;][]{Ricker2015}. Our aim is to determine how well the predicted instability domains reproduce the locations and extent of the regions occupied by these pulsators in the colour--magnitude diagram (CMD). Studying both classes provides complementary tests of the excitation calculations, covering the low-order pressure and gravity modes characteristic of $\beta$\,Cep stars and the high-order gravity modes characteristic of SPB stars. To establish empirical distributions suitable for this comparison, we first select samples of $\beta$\,Cep and SPB stars, as described in \autoref{sec:DR4Dataset}. Our approach to modelling their distributions in the CMD is presented in \autoref{sec:CMDDeconvolving}. The stellar models and theoretical instability predictions used in the comparison are introduced in \autoref{sec:TheoreticalIS}. In \autoref{sec:CompTheoEmpirical}, we compare the empirical distributions with the theoretical instability domains to identify regions of agreement and potential discrepancies. Finally, we discuss the results and present our conclusions in \autoref{sec:Conclusion}.

%In this paper, we investigate how well theoretical instability predictions comply with observed $\beta$\,Cep and SPB distributions from the {\it Gaia\/} mission \citep{Brown2016}, notably its Data Release 4 \citep[DR4,][]{Brown2026}, accompanied by light curves from the Transiting Exoplanet Survey Satellite \citep[TESS,][]{Ricker2015}. We introduce the selection of the samples of representative $\beta$\,Cep and SPB stars with high purity in \autoref{sec:DR4Dataset}. Our model of their occupation in the colour-magnitude diagram (CMD) is discussed in \autoref{sec:CMDDeconvolving}, while our  theoretical descriptions are presented in \autoref{sec:TheoreticalIS}. We subsequently discuss the comparison between the theoretical and empirical distributions in \autoref{sec:CompTheoEmpirical} and conclude in \autoref{sec:Conclusion}.

%%%%%%%%%%%%%%%%%%%%%%%%%%%%%%%%%%%%%%%%%%%%%%%%%%%%%%%%%%%%%%
\section{The \gaia DR4 dataset}\label{sec:DR4Dataset}

\subsection{The $\beta$ Cep sample}\label{sec:bCep_sample_DR4}
\begin{figure}
    \centering
    \includegraphics[width=\linewidth]{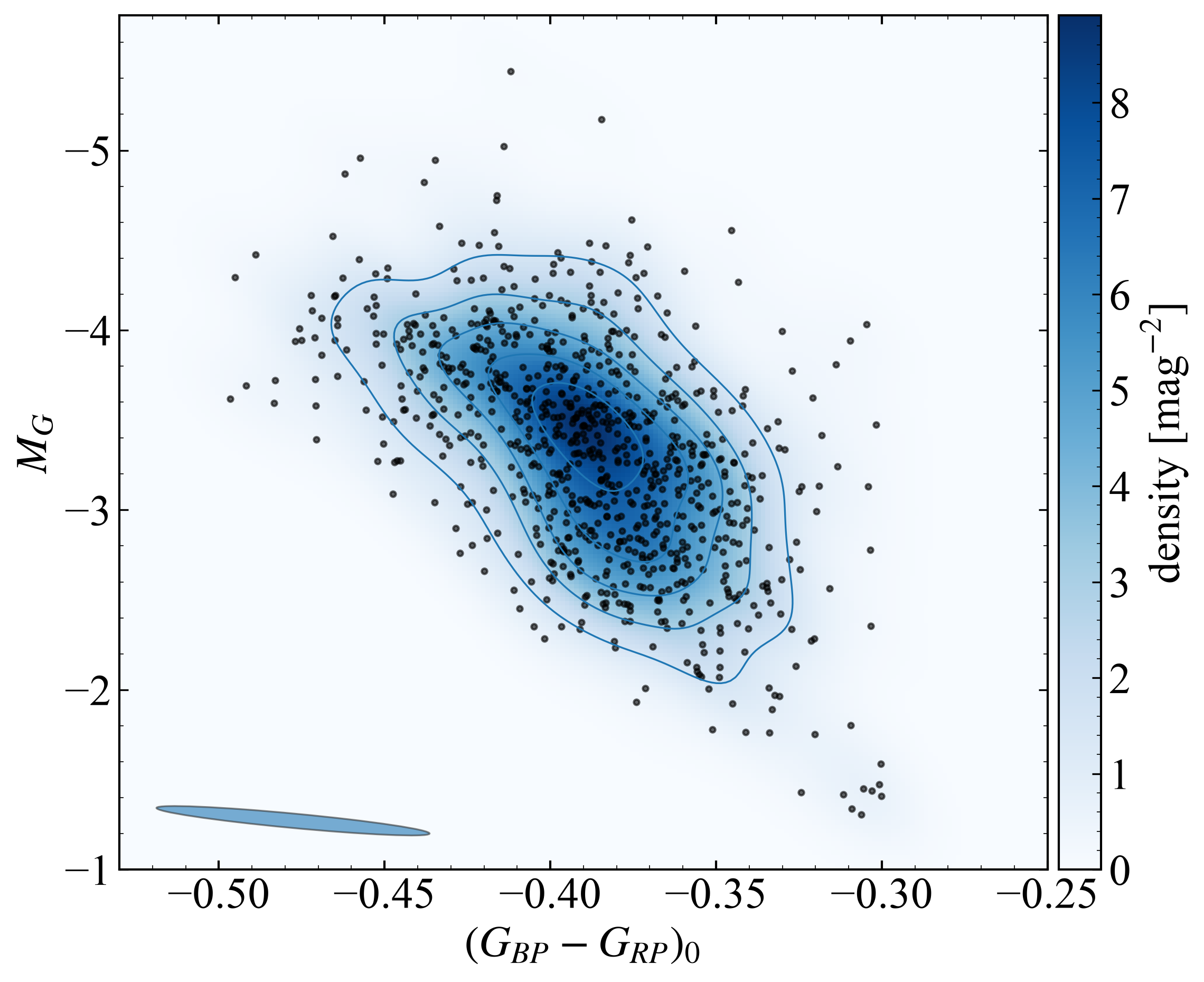}
        \caption{Observed distribution of the $\beta$ Cep stars in the DR4  CMD overlayed with a kernel density estimate of the observed distribution. A typical error ellipse is drawn in the lower left corner.}
    \label{fig:bcep_kde}
\end{figure}

%----------------------------------
The starting points of the $\beta$ Cep sample are the primary \gaia DR4 sources identified as variable in the general variability detection step \citep[GVD probability > 0.5; ][]{Gavras2026} with at least 40 data points in the epoch photometry. From this sample we selected bright ($G \le 13$) stars that are located in or near the expected theoretical instability strip, using: 
\begin{align}
M_G & \in [-6.5, \ -1.5] \\
(\bp - \rp)_0 & \in [-0.5, \ -0.3]. 
\end{align}
We refer to Sect. \ref{sec:theoretical_instab_strips]} for a justification of these intervals and Appendix\,\ref{App:CMD-location} for the dereddening and uncertainties. We limited ourselves to sources with a good parallax: $\varpi / \sigma_{\varpi} > 5$ so that a precise absolute magnitude ($M_G$) can be determined. We filtered those sources with a dominant frequency $\nu_1$ in the range [3.8, 11]\,d$^{-1}$ from \gaia photometry following the pure $\beta\,$Cep sample by \citet{Shitrit2026} and 
adopted a false alarm probability FAP $< 10^{-3}$. We excluded sources that have a frequency $\nu_1$ close to the harmonics of the spin frequency of the \gaia spacecraft: $|\nu_1 - 4 k \,\rm{d}^{-1}| \le 0.05$ d$^{-1}$ with $k = 1,2,3, \cdots$ \citep[cf.,][]{DeRidder2023}.
Using the prescription outlined in \citet{Huijse2026a}, we filtered out those sources that likely show a spurious (i.e. instrumental) signal. This leads to a sample of 865 $\beta$ Cep stars which is shown in Fig. \ref{fig:bcep_kde}, together with a kernel density estimate (KDE) of the observed distribution.

\begin{figure}
    \centering
    \includegraphics[width=0.85\linewidth]{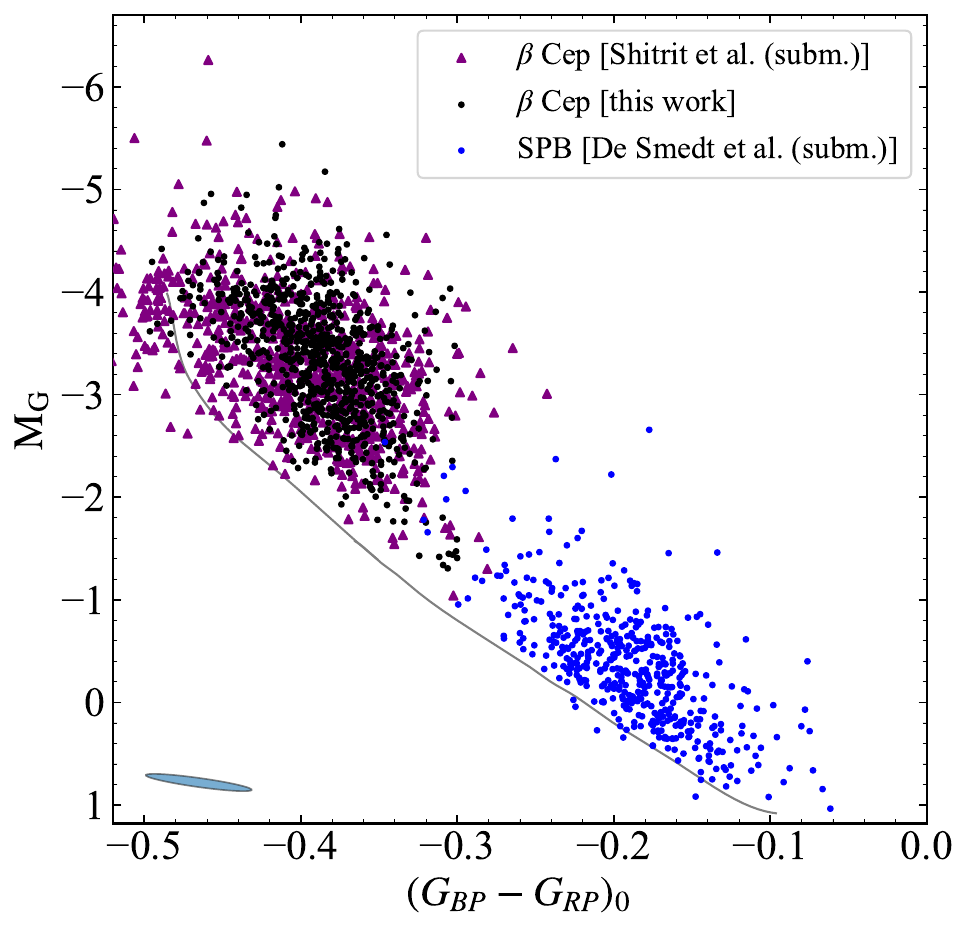}
    \caption{CMD of our two selected samples of B-type pulsators.
    %and the instability strips. 
    Plotted are 865 $\beta$\,Cep pulsators and 597 SPB pulsators. We additionally show the $\beta\,$Cep sample from \citet{Shitrit2026} (their Fig.\,6) with the $G$ magnitude requirements adopted in this work. 
    The gray line denotes the theoretical zero-age main sequence.
    The median uncertainty ellipse for the data used in this work is shown in the bottom left corner.  }
    \label{fig:observed_distributions}
\end{figure}

To investigate the completeness of our Gaia $\beta$ Cep sample, we use the large catalogue of 1130 \bcep stars assembled by \citet{Shitrit2026} from literature search and archival ground-based data.
From their sample we confidently identify the \textit{Gaia}\,DR4 source ID number for 1121\,pulsators within 0.3'' of which 1023 are within the selected brightness range ($G \le 13$).
The samples have an overlap of 451 targets.
Of our sample, 423 pulsators (49\% of all our 865 \textit{Gaia}\,DR4 identified $\beta$\,Cep) are also classified as $\beta$\,Cep pulsators of which 226 (26\%) are pure $\beta$\,Cep pulsators and 197 (23\%) are hybrids which also contain high radial order g\,modes.
There are 28 targets (3\%) in our sample that are not classified as confirmed $\beta$\,Cep by \citet{Shitrit2026}, 19 of which are candidates, six lack TESS light curves, and 3 are judged not to be of $\beta$\,Cep nature by \citet{Shitrit2026}. 
Fig.\,\ref{fig:observed_distributions} shows the observed pulsators for which an ESP-HS extinction available in the \textit{Gaia} DR4 CMD. 
The DR4 sample composed in this work and the one distilled by \citet{Shitrit2026} show strong correspondence and populate a similar region in the CMD, with the sample of \citet{Shitrit2026} having a higher amount of more blue targets. 

%Using the available sample of \citet{Shitrit2026} confirmed $\beta$\,Cep targets with a confident \gaia\,DR4 identification, we can compare the general variability classification of \citet{Gavras2026}. 
%We find that 474 (42\% of the 1121 identified sample) are also classified as $\beta$\,Cep by \citet{Gavras2026}, 96 (9\%) are classified as not a $\beta$\,Cep, and 551 do not have a classification (49\%). 

Using the \citet{Shitrit2026} $\beta$\,Cep stars with a confident \gaia\,DR4 identification (1121 stars), we can assess the DR4 variability classification of \citet{Chornay2026}.
Of these, 1007 are identified as variable by the GVD \citep{Gavras2026}.
Only 474 (42\%) are classified as $\beta$\,Cep variables, 222 (20\%), and the remaining 425 (38\%) have no classification, 114 of which are not identified as variable by the GVD.
Selecting on the DR4 BCEP class would therefore miss more than half of the known $\beta$\,Cep pulsators, which motivates the dedicated selection described above.

\subsection{The SPB sample}
%--------------------------

%Slowly-pulsating B (SPB) stars show high radial order modes with pulsation periods between 1 and 3\,d. -> already in intro
For the SPB pulsators we consider the sample from \citet{desmedt2026}. They identified 
an unprecedented sample of genuine SPB pulsators by combining \textit{Gaia}\,DR4 and TESS data. 
This sample was obtained starting from an initial SPB candidate list determined by 
\citet{Chornay2026}, restricting to stars with at least 40 epochs in photometry in the \textit{Gaia}\,DR4 catalogue and the g\,mode pulsators with a mass above 2.5\,M$_\odot$
from the DR3 g\,mode pulsator sample composed by \citet{Aerts2025}.
The genuine sample of SPB pulsators was subsequently determined from these two initial samples through frequency prewhitening of the corresponding TESS light curves and by demanding at least three independent frequencies in the g\,mode frequency regime, after filtering for possible rotational and orbital frequencies and harmonics or combinations. 

\begin{figure}
    \centering
    \includegraphics[width=\linewidth]{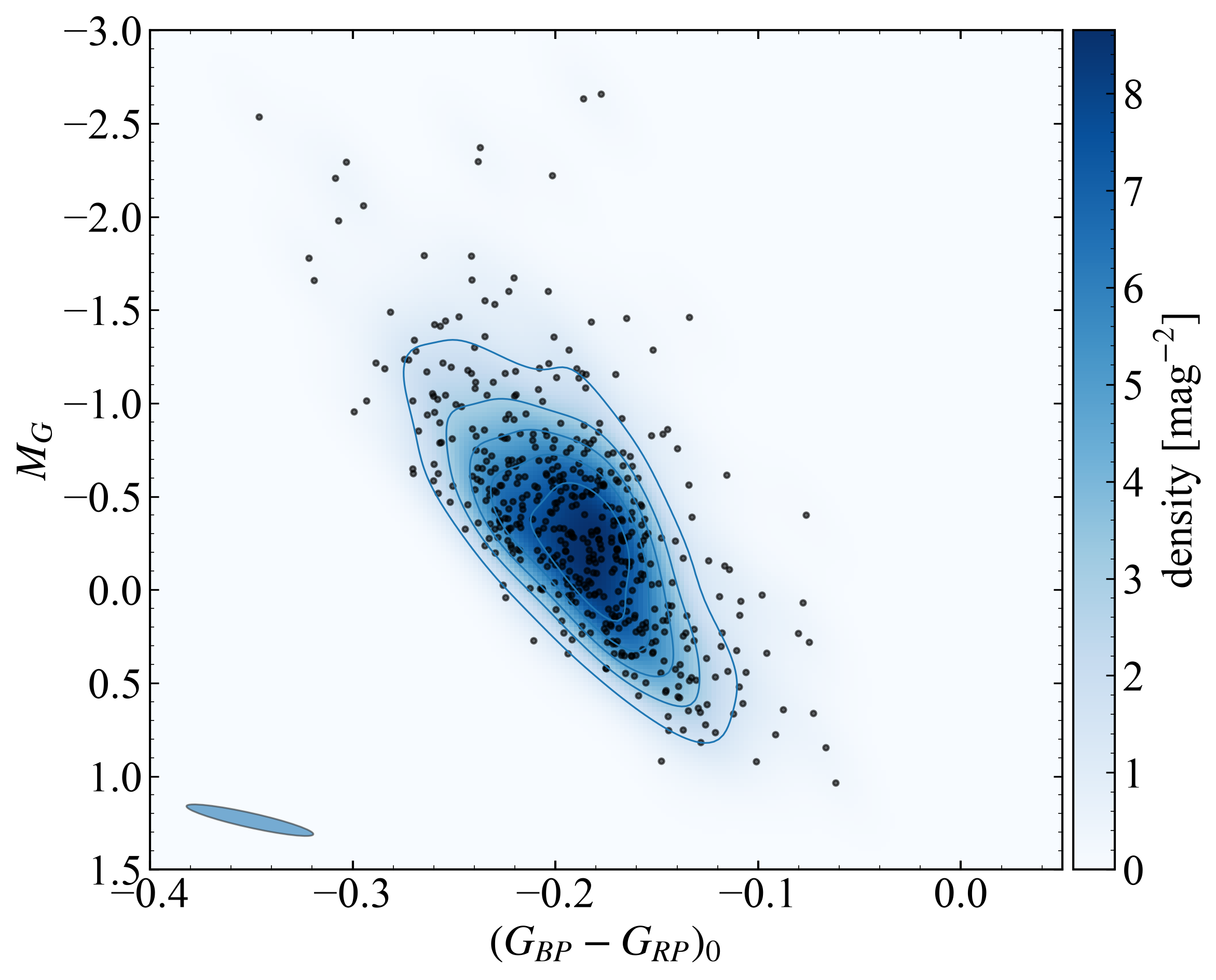}
        \caption{Same as Fig.\,\ref{fig:bcep_kde} but for the SPB sample.}    
%        Observed distribution of the SPB stars in a colour-magnitude diagram overlayed with a kernel density estimate of the observed distribution.}
    \label{fig:spb_kde}
\end{figure}

The genuine SPB pulsators consists of 597 stars, of which four stars are shared with the full sample of \citet{Shitrit2026} of which 3 share the SPB classification and 1 target is classified as not a $\beta$\,Cep or SPB candidate.
The sample of SPB stars is shown in Fig.\,\ref{fig:observed_distributions} together with the $\beta$\,Cep sample and in Fig.\,\ref{fig:spb_kde} with a KDE of the observed distribution. 

%%%%%%%%%%%%%%%%%%%%%%%%%%%%%%%%%%%%%%%%%%%%%%%%%%%%%%%%%%%%%%
\section{Deconvolving the samples in the CMD}\label{sec:CMDDeconvolving}
%--------------------------------------------------
The observed samples in Figs.\,\ref{fig:bcep_kde} and \ref{fig:spb_kde} do not show the true density in the CMD, but one that is broadened by the observational uncertainties. This is particularly true for the $\beta$ Cep sample for which the reddening uncertainty is large. To compare with the theoretically expected distributions it is useful to estimate the underlying distribution, a procedure that we call ``deconvolving'' the sample. 

Formally, we have a dataset $\mathcal{D}$ of $\bx_n$ observed positions in the CMD, and we denote with $\bz_n$ the true but unknown positions. We assume that the difference between them is due to Gaussian noise with a covariance matrix $\bS_n$ derived from the \gaia uncertainties:
\begin{equation}
  \bx_n = \bz_n + \bepsilon_n\, ,
\end{equation}
where $\bepsilon_n\sim\mathcal{N}(\bzero,\bS_n)$. We further assume that the true positions $\bz_n$ are drawn from an unknown 2-dimensional probability density $f$, which we would like to deduce: 
\begin{equation}
  p(\bx_n\mid f) = \int f(\bt)\,\mathcal{N}(\bx_n\mid\bt,\bS_n)\,d\bt ,
  \label{eq:prob_xn}
\end{equation}
where $\bt$ is the position in the CMD.
Recovering $f$ is an ill-posed problem, and therefore requires
a prior to regularize the solution, for example assuming that $f$ is a sufficiently smooth distribution in the CMD. Describing smooth functions is the core feature of Gaussian Processes \citep[GP, e.g.~][]{Aigrain2023}, and using a GP as a prior for $f$ therefore seems natural. However, GPs are notoriously computationally demanding and this is even more so for density estimation than for ordinary regression as the computation time now strongly scales with the size and the resolution of the area in the CMD that needs to be modelled.
We therefore implemented an approach that reduces the computational cost. First, we 
parametrized the deconvolved density $f$ as a sum of Gaussians centered on a sufficiently dense fixed lattice at positions $\bc_{ij}$ in the CMD:
\begin{equation}
f(\bt) = \sum_{ij} w_{ij} \ \mathcal{N}(\bt \mid \bc_{ij}, \bH)\,.
\label{eq:f_gaussian_sum}
\end{equation}
$\bH \equiv {\rm diag}(h^2_1, h^2_2)$ is a covariance matrix, taken to be identical for each Gaussian. The standard deviations $h_1$ and $h_2$ determine the resolution of the deconvolved density, and must therefore be taken sufficiently small, for example $h_1 = 0.01$ in the $(\bp - \rp)$ direction, and $h_2 = 0.1$ in the $M_G$ direction. 
Only the (normalized) weights $w_{ij}$ are unknown, $\bc_{ij}$ and $\bH$ are fixed. This parametrisation has the advantage that the convolution with the measurement errors can now be done analytically, that is, the integral in Eq.~\eqref{eq:prob_xn} does not need to be computed numerically, but can be derived to be 
\begin{equation}
\label{eq:p_xn_mid_w}
    p(\bx_n\mid \bw) = \sum_{ij} w_{ij} \ \mathcal{N}(\bx_n\mid \bc_{ij}, \bH + \bS_n).
\end{equation}
The total likelihood of all points $\bx_n$ then becomes
\begin{equation}
L(\bw) = \prod_{n=1}^N p(\bx_n\mid \bw).
\end{equation}

We imposed smoothness on $f$ by enforcing that the weights $w_{ij}$ in Eq.~(\ref{eq:p_xn_mid_w}) can only vary smoothly in the CMD. Since GPs describe smooth functions that are unbounded, we used a softmax mapping to enforce a function that returns only positive values and sums to one, as needed for the weights $w_{ij}$:
\begin{equation}
\label{eq:weights_softmax}
w_{ij} \equiv w(\bc_{ij}) = \left. e^{g(\bc_{ij})} \ \middle/ \ \sum_{kl} e^{g(\bc_{kl})} \right. 
\end{equation}
and we put a GP prior on the (unbound) function $g$: 
\begin{equation}
g \sim \mathcal{GP}(\bmu, k).
\end{equation}
More details on the mean function $\bmu$ and covariance function $k(\cdot, \cdot)$ we used for the GP, as well as information on the relevant hyperparameters $\bpsi$ and latent variables $\by$ are given in Appendix\,\ref{appendix:GPprior}.

\begin{figure}
    \centering
    \includegraphics[width=\linewidth]{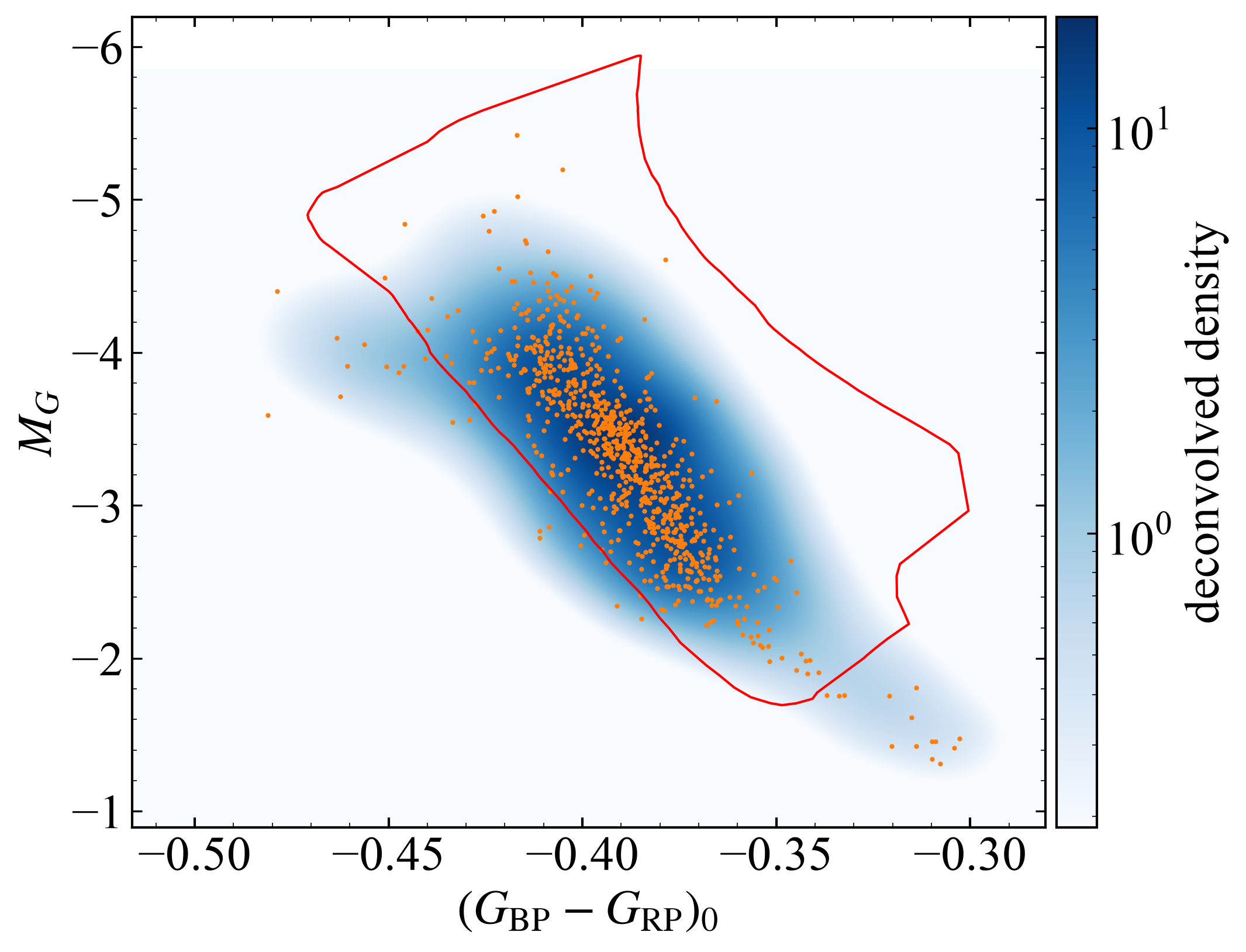}
        \caption{Deconvolved distribution of the $\beta$ Cep stars. The red line shows the calculated instability strip from Sect.\,\ref{sec:theoretical_instab_strips]}.}
    \label{fig:bcep_deconvolved}
\end{figure}

\begin{figure}
    \centering
    \includegraphics[width=\linewidth]{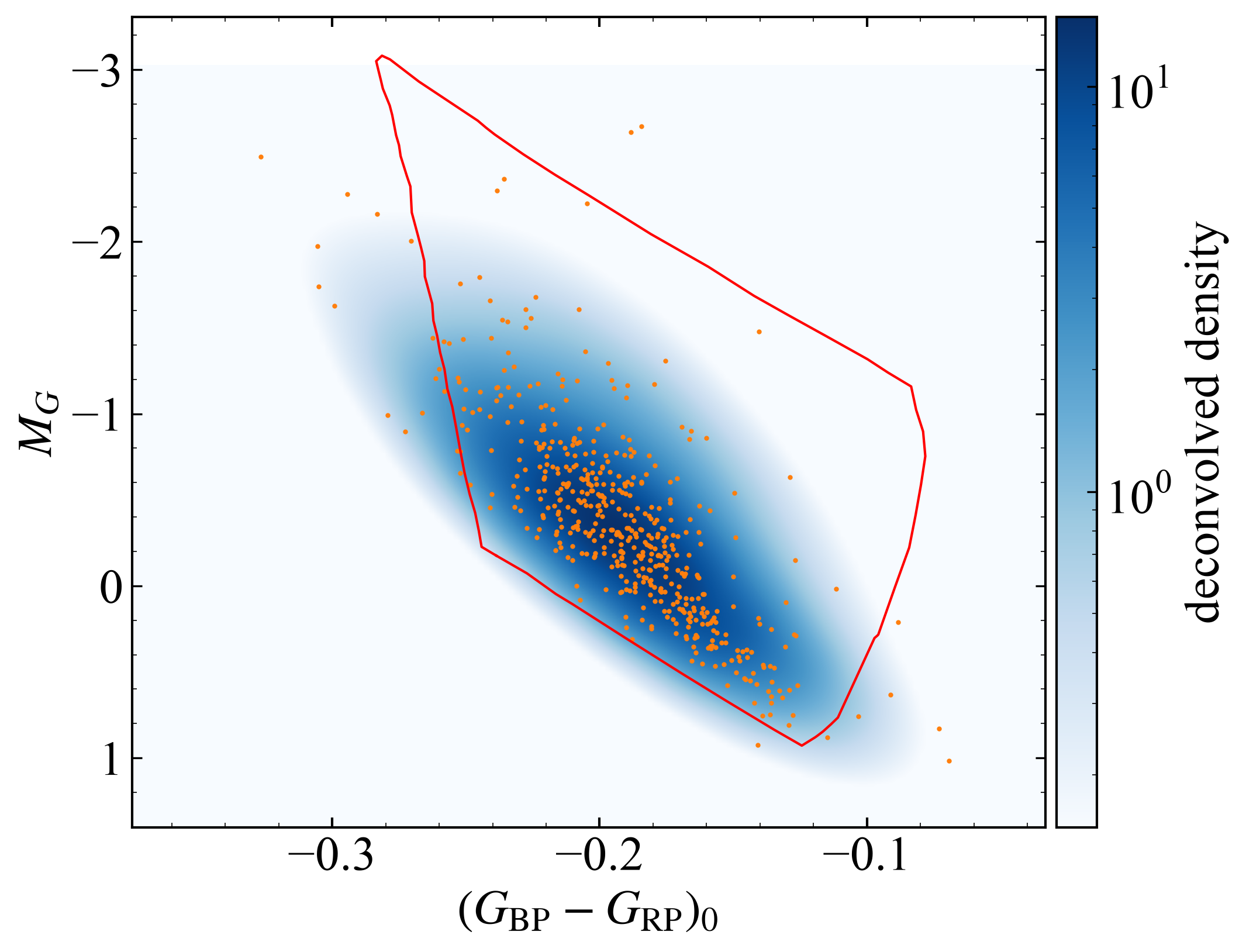}
        \caption{Deconvolved distribution of the SPB stars. The red line shows the calculated instability strip from Sect.\,\ref{sec:theoretical_instab_strips]}.}
    \label{fig:spb_deconvolved}
\end{figure}

For given hyperparameters $\bpsi$ and latent variables $\by$, the deconvolved density is 
\begin{equation}
\label{eq:f_mid_psi_y}
f(\bt\mid\bpsi,\by)=\sum_{ij} w_{ij}(\bpsi,\by) \cdot\mathcal N(\bt\mid\bc_{ij},\bH).
\end{equation}
We sampled the posterior $p(\by,\bpsi\mid\mathcal D)$ with an MCMC No U-Turn Sampler \citep[NUTS;][]{Hoffman2014}, as implemented in NumPyro \citep{Phan2019}. From these samples we computed the mean distribution
\begin{equation}
{\rm E}[f(\bt \mid \bpsi, \by)] 
    = \int f(\bt \mid \bpsi, \by) \ p(\by, \bpsi \mid \mathcal{D}) \ d\by \ d\bpsi
\end{equation}
 which we call the ``deconvolved'' distribution. We plot the outcome in blue shades in Fig.~\ref{fig:bcep_deconvolved} for the \bcep sample, and in Fig.~\ref{fig:spb_deconvolved} for the SPB sample. The denoising of the individual stars observed in the CMD at positions $\bx_n$ having an empirical covariance matrix $\bS_n$ can be computed using Bayes' law:
\begin{equation}
p(\bz_n=\bt\mid \bx_n, \mathcal D) = \int \frac{\mathcal N(\bx_n\mid\bt,\bS_n)\, f(\bt\mid\bw)}{p(\bx_n\mid\bw)}\; p(\bw\mid\mathcal D)\, d\bw.
\end{equation}
 The denoised position in the CMD is then obtained by computing the expected values ${\rm E}[\bz_n\mid\bx_n, \mathcal{D}]$. These are depicted as dots in Figs.\,\ref{fig:bcep_deconvolved} and \ref{fig:spb_deconvolved}.

As expected the deconvolved distributions are narrower than the observed ones. Somewhat surprising is that they are more concentrated towards the blue/faint edge of the instability strip, leaving a marked gap around brighter/redder edge. We experimented with other methods to deconvolve the observed sample (including e.g.~a Gaussian mixture with a stick-breaking prior), and this result seems to be robust. One possible explanation could be an overestimation of the reddening/extinction by the \gaia DR4 ESP-HS pipeline.

%%%%%%%%%%%%%%%%%%%%%%%%%%%%%%%%%%%%%%%%%%%%%%%%%%%%%%%%%%%%

\begin{figure*} 
    \centering 
    \begin{subfigure}{0.5\linewidth} 
        \centering 
        \includegraphics[width=\linewidth]{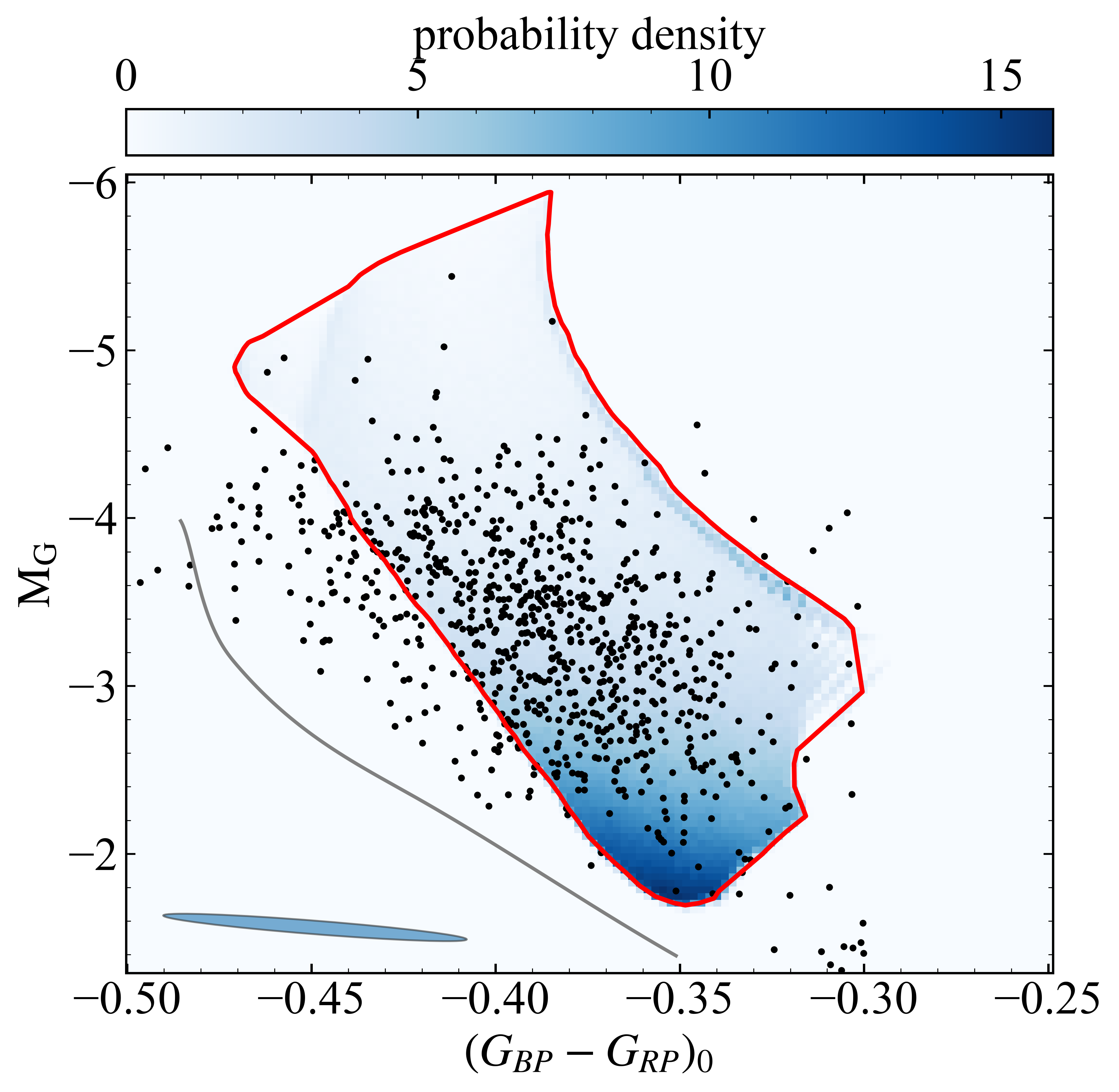} 
    \end{subfigure} 
    \hfill 
    \begin{subfigure}{0.48\linewidth} 
        \centering 
        \includegraphics[width=\linewidth]{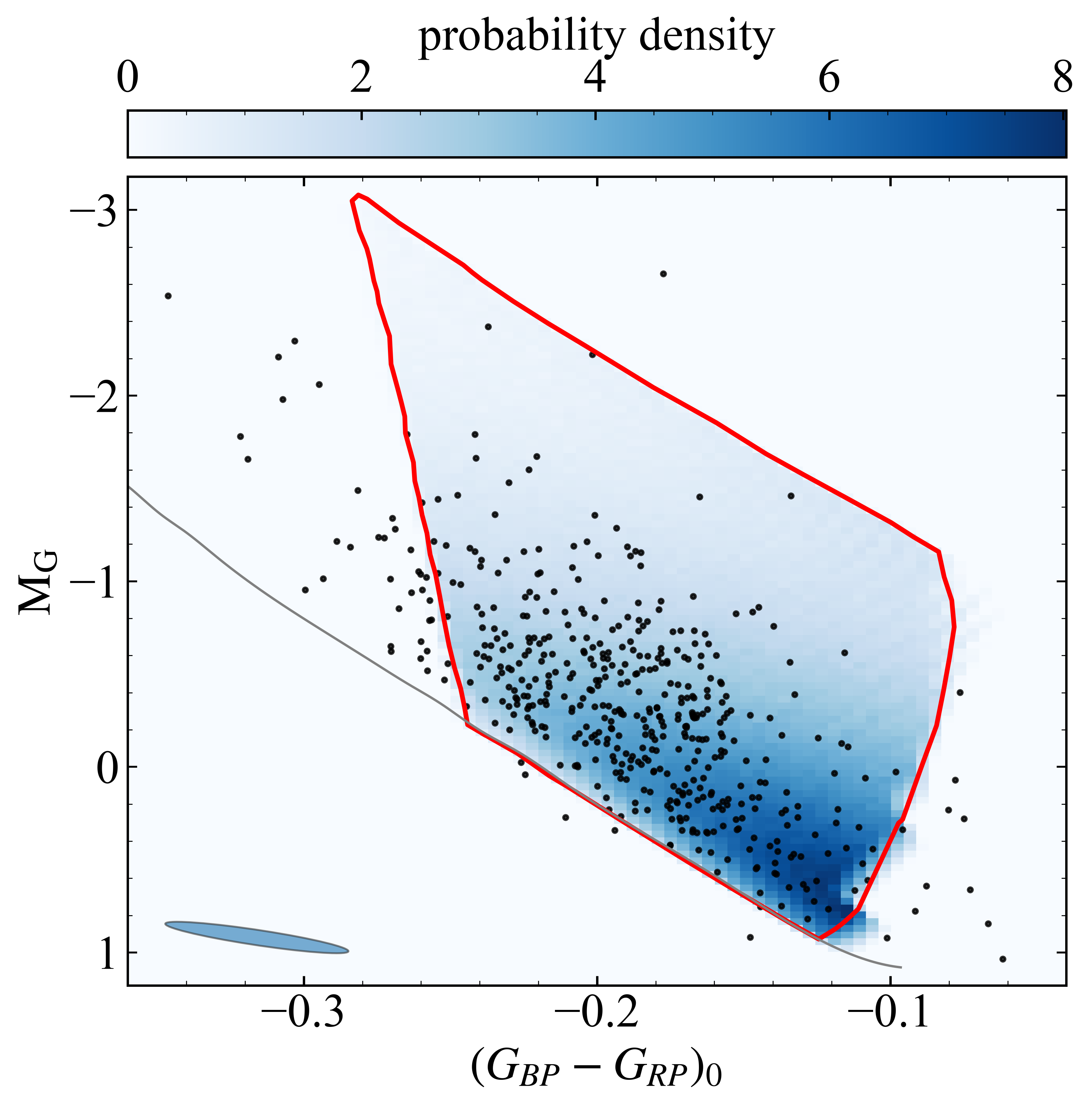} 

    \end{subfigure} 
    \caption{Observational colour-magnitude diagrams with the instability strips (red), the theoretical probabilities, the observed pulsators (black circles), and the theoretical zero-age main sequence (gray). The left panel shows the $\beta$\,Cep regime and the right panel the SPB regime. The median error ellipses are shown concentrically in the lower-left corner of each panel.} \label{fig:observation_vs_theory_CMD} 
\end{figure*}

\section{Theoretical distribution in the CMD}\label{sec:TheoreticalIS}
\label{sec:theoretical_instab_strips]}
We compare the observed samples of pulsators to theoretical excitation predictions. 
These predictions are based on non-rotating main sequence stellar evolution model tracks calculated using the Code Li\'egeois d'\'Evolution Stellaire (CL\'ES, \citealp{Scuflaire2008a}). 
The stability was determined using the nonadiabatic oscillation code MAD \citep{Dupret2001,Dupret2002}. 

\subsection{Evolutionary and instability calculations}
Following \citet{Fellay2026PhD} and using similar input physics as adopted by \citet{Fellay2026}, we extended the stellar model grid computed with CL\'ES to cover an appropriate mass regime for this work. Our tuned grid for this paper covers initial masses of $2.5$--$8.0\,\rm{M}_\odot$ for SPB stars in steps of $0.1\,\rm{M}_\odot$ 
and $7.4$--$25.0\,\rm{M}_\odot$ for $\beta$\,Cep stars in steps of $0.2\,\rm{M}_\odot$. 
 We adopted an initial hydrogen mass fraction of $X=0.72$, a initial metallicity of $Z=0.015$, a mixing-length parameter for convection of $\alpha_{\mathrm{MLT}}=2.0$ \citep{Cox1968}, and a step overshooting with parameter $\alpha_{\mathrm{over}}=0.2$ and with the adiabatic temperature gradient in the overshoot zone. The models use the solar abundance mixture following \citet{Asplund2009}, the FreeEOS equation of state \citep{Irwin2012}, the OPAL opacities \citep{Iglesias1996}, and the nuclear reaction rates of \citet{Reaction2011}. We evolved each track until the central hydrogen mass fraction reached $X_{\mathrm{c}}=0.05$ to compute the borders of the SPB strip and until $X_{\mathrm{c}}=0.01$ for the $\beta$\,Cep strip.
For the outer boundary conditions, we used the temperature-optical depth $\left(T(\tau)\right)$ relation from Model\,C of \citet{Atmosphere1981} for the SPB models and a grey Eddington atmosphere for the $\beta$\,Cep models. 

 We then evaluated mode stability for each stellar model with MAD, adopting the frozen-convection approximation for both grids. 
We calculated the stability of zonal $(m=0)$ radial ($l=0$, $n \leq5$) and dipole ($l=1$, $|n|\leq6$) modes for the $\beta$\,Cep regime and zonal dipole modes for the SPB regime with $(-100 \leq n \leq -10)$.
We refer to \citet{Fellay2026} for the full details on the stellar and asteroseismic model computations
The stellar tracks and corresponding asteroseismic instability strips (IS) are shown in Fig.\,\ref{fig:IS_logT_logL}. 
The instability strips were determined using piecewise linear $\alpha$-shapes for $\alpha = 0.2$
The corresponding Gaia magnitude $(\rm{M}_{\rm{G}})$ and colour $(G_{\rm{BP}}-G_{\rm{RP}})$ of the stellar models were subsequently inferred from the global and surface properties (effective temperature, luminosity, and surface gravity) interpolating the results by \citet{Chen2019}.
This was done assuming solar abundances and dereddened colour $(A_V=0)$, which are reasonable choices for pulsating B stars in the solar neighbourhood \citep{Shitrit2026}.

\subsection{Predicted distribution in the CMD}
The calculations of the stellar tracks and their asteroseismic predictions for the oscillation modes lead to instability strips as shown in Fig.\,\ref{fig:IS_logT_logL} for the $\beta$\,Cep and SPB pulsators, where we compare them with the strips obtained by \citet{Burssens2020}, who adopted different codes and input physics. 
%The $\beta$\,Cep instability strip is calculated for zonal pulsations ($m=0$) with radial order $n\leq5$ for radial modes ($l =0$) and radial order $|n|\leq6$ for dipole modes ($l=1$).
%The SPB instability strip is calculated for dipole modes with $m=0$ and radial order $n\leq -10$.
% is repetition
While an instability strip denotes a region in the HRD where pulsators are expected, it does not give information on the distribution of the pulsators within the instability strip. 
Indeed, star formation and stellar evolution aspects play a key role.
All stars are subjected to an initial mass function (IMF) and different evolutionary time scales according to their birth mass and metallicity. The IMF strongly favours lower mass stars when it comes to densities in the HRD. 
In addition, and as discussed in the introduction, unknown mode excitation and mode selection mechanisms remain for both $\beta$\,Cep and SPB stars. Therefore, in what follows, we use a simplified model that takes into account the IMF, the evolutionary time scales, and the observational selection effects $G \le 13$ and $\varpi/\sigma_{\varpi} \ge 5$. 

We determine the predicted distribution in the instability strip assuming a Salpeter IMF function \citep{Salpeter1955}  and a continuous star formation rate. 
We assume no particular amplitude selection mechanism, i.e.~we assume that stars with unstable modes are equally likely throughout the instability strip. We acknowledge this may not be completely realistic
\citep[e.g.,][]{Moravveji2016,Papics2017}, but prefer this simplification over uncertain assumptions about mode excitation across the strips, also in view of the different types of mode physics for the two types of pulsators treated here. Under these assumptions and 
for a star of mass $M$ with a main sequence time span $\tau_{\rm span}(M)$, the joint density $P(\tau, M)$ is:
\begin{equation}
\label{Eq:true_distribution_text}
P(\tau,M) =
    \begin{cases}
    M^{-\alpha}/Z, & 0 \le \tau < \tau_{\rm span}(M),\\[4pt]
    0, & \text{otherwise},
    \end{cases}
\end{equation}
where we take $\alpha = 2.35$ (Salpeter IMF) and the normalization $(Z)$ is described in Eq.\,\eqref{eq:Z}.
The corresponding distribution in the HRD was obtained by sampling the mass-age distribution and interpolating the corresponding effective temperature and luminosity from the stellar tracks used to determine the stellar instability within the CL\'ES grid. 

The assumed true distribution in Eq.\,\eqref{Eq:true_distribution_text} represents the assumed underlying distribution over the full population of stars, but does not account for the observational biases. 
For example, as more massive main sequence stars are brighter, these can be observed to larger distances compared to lower mass stars for the same upper limit in magnitude. 
Hence, we aim to estimate the probability distribution of the observed $(s=1)$ \textit{Gaia} magnitude $(\rm{M}_{\rm{G}})$ and colour $(C = G_{\rm{BP}}-G_{\rm{RP}})$ given an underlying mass and age distribution:
\begin{equation}
P(\mg, C \mid s=1) = \iint P(\mg, C, \tau, M \mid s=1) \ \dd\tau\, \dd M.
\end{equation}
How many stars we detect given the observational constraints mentioned above depends on their distribution in the Milky Way as well as on the distribution of the extinction. We modelled the distribution of stars in the Galaxy as a thin disc with a number density $n(\bx)$ exponentially decreasing in the horizontal and vertical directions
\begin{equation}
    n(\bx) \propto e^{-R/h_R} e^{-|z|/h_z},
\end{equation}
with the radial extent $R \leq R_{\rm max} = 15$\,kpc, the radial scale length $h_R=2.6$\,kpc, and the vertical coordinate $(z)$ with corresponding vertical scale height ($h_z = 0.05$ kpc).
Placing the Sun at $\vb{x}_\odot = (8.2, 0, 0.02)$\,kpc, we estimate the observed \textit{Gaia} apparent magnitude $(G)$ and parallax $(\varpi)$, assuming the same functional form of the thin disc distribution for dust extinction with scaling heights $h_{R,d} = 2.6$\,kpc and $h_{d} = 0.1$\,kpc. 
We refer to Appendix\,\ref{App:predicted distribution} for the details on the selection bias estimation. 

The predicted distribution accounting for observational biases in the CMD are shown in Fig.\,\ref{fig:observation_vs_theory_CMD} for the $\beta$\,Cep and SPB pulsators. 
The weighting with the IMF is immediately clear in the decreasing density towards lower magnitude and colour. 
Similarly, the continuous star formation rate causes a decreasing density towards lower magnitude and higher colour. 
These density gradients are flattened compared to the true gradients due to the observational biases favouring brighter stars. 

Figure\,\ref{fig:observation_vs_theory_CMD} additionally shows the zero-age main sequence (ZAMS) and instability strip as gray and red lines, respectively. 
The theoretical boundaries of the ZAMS and instability strips give rise to the colour and magnitude cuts used in the $\beta$\,Cep sample selection described in Section\,\ref{sec:bCep_sample_DR4}. 

% \begin{figure*}
%     \centering
%     \includegraphics[width=\linewidth]{figures/bCep_dist.pdf}
%     \caption{Gaia $\beta$\,Cep (black) overplotted on the predicted pulsating distribution from the instability strip, IMF, and age constraints for different initial metallicities. The red line denotes the corresponding calculated instability strip. The models assume $\log D_{\rm mix} = 5.0$ and $f_{\rm ov} = 0.015$ (others available: logD=1.0, 2.0, 3.0, 4.0, 5.0, 6.0, and fov = 0.005, 0.010. 0.015, 0.020, 0.025, 0.030, 0.035). The lower $\beta$\,Cep are in the SPB regime, making them hybrid candidates. The observed distribution does not correspond (at all) with the theoretically predicted distribution. Systematic? Instrumental? Rotation?  I will add the observational uncertainties shortly. }
%     \label{fig:bCep_distribution}
% \end{figure*}

% \begin{figure}
%     \centering
%     \includegraphics[width=0.85\linewidth]{figures/marginal_BPRP.pdf}
%         \caption{Marginal distribution of BP$-$RP of Fig.\,\ref{fig:bCep_distribution}}

%     \label{fig:placeholder}
% \end{figure}

% \begin{figure}
%     \centering
%     \includegraphics[width=0.8\linewidth]{figures/marginal_MG.pdf}
%     \caption{Marginal distribution of $\rm{M}_{\rm{G}}$ of Fig.\,\ref{fig:bCep_distribution}}
%     \label{fig:placeholder}
% \end{figure}

%%%%%%%%%%%%%%%%%%%%%%%%%%%%%%%%%%%%%%%%%%%%%%%%%%%%%%%%%%%%%%

\section{Comparison between theoretical and empirical distributions}\label{sec:CompTheoEmpirical}
We now compare the observed pulsators with the expectations from theory on multiple aspects. 
We first look at the distribution of the pulsators with respect to the predicted strips, following the classical method of solely considering the location in the HRD. 
Additionally, we compare the distributions of the pulsators with the predicted distributions, and we investigate the correlation with the frequency of the dominant modes.

\subsection{Instability strip mapping}
%----------------------------------------
\begin{figure}
    \centering
    \includegraphics[width=\linewidth]{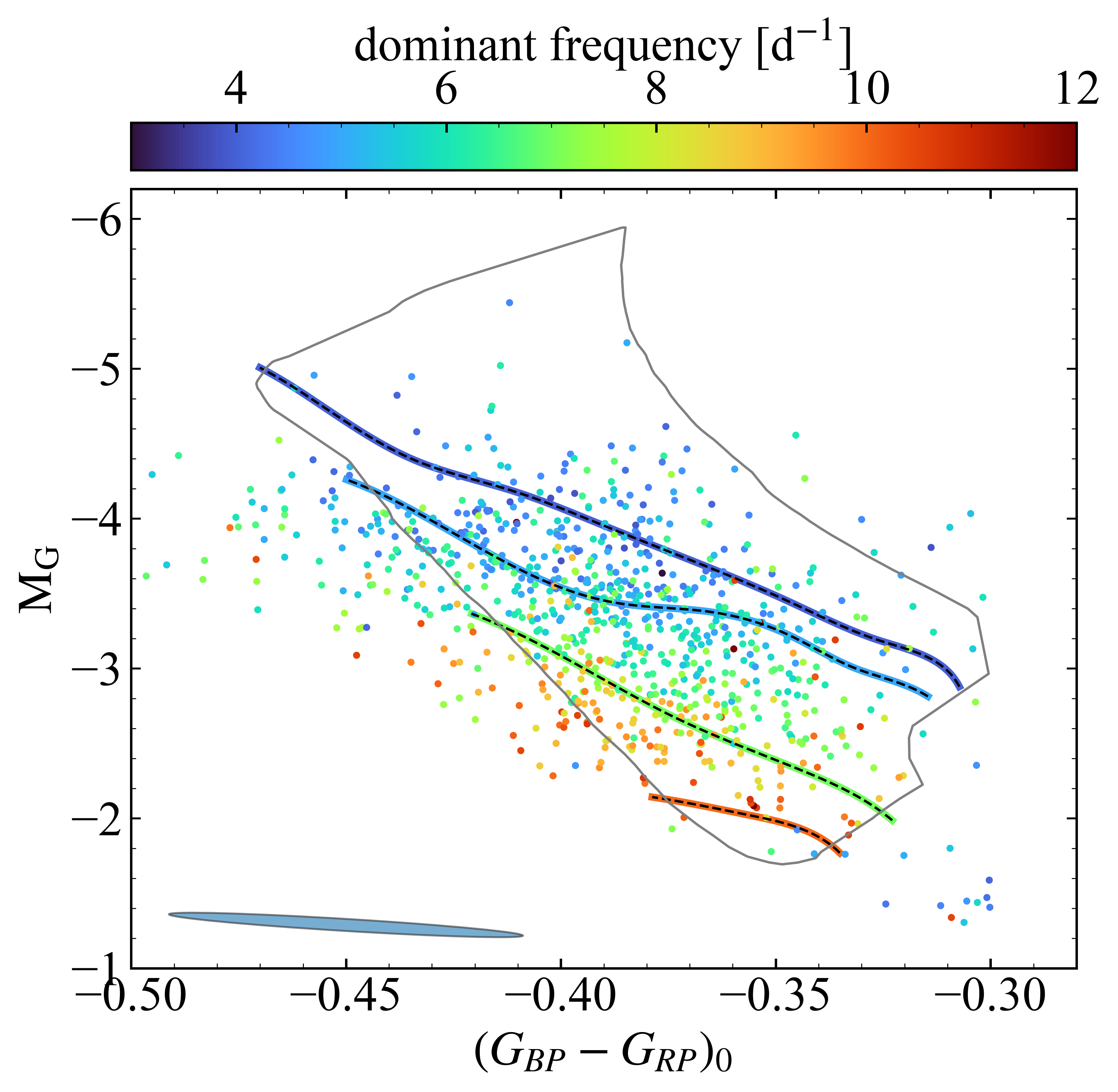}
    \caption{CMD of observed distribution of the 865 $\beta$\,Cep stars coloured with the main frequency found in the {\it Gaia\/} DR4 light curve. We additionally show lines indicating theoretical predictions of the dominant mode frequency following the same colour scheme (top to bottom: 4\,d$^{-1}$, 5\,d$^{-1}$, 7\,d$^{-1}$, and 10\,d$^{-1}$). The ellipse in the bottom left corner shows the median error. }
    \label{fig:dominant_frequency_bCep}
\end{figure}

\begin{figure}
    \centering
    \includegraphics[width=\linewidth]{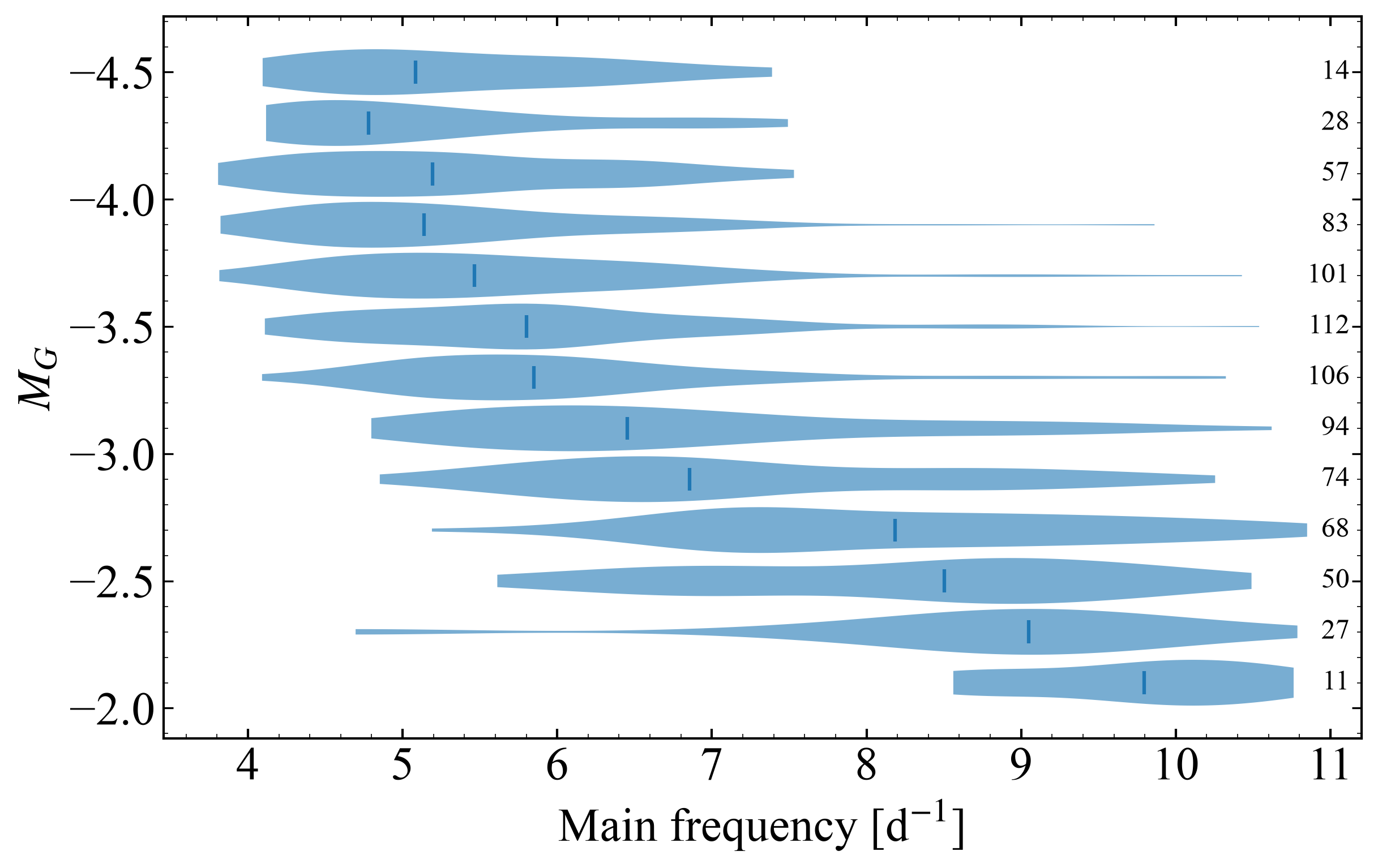}
        \caption{Violin plot of the observed distribution of the dominant (main) frequency in the \gaia DR4 epoch $G$ photometry, as a function of bins of the absolute $M_G$ magnitude for the $\beta$\,Cep sample.}
    \label{fig:bcep_violin_freq}
\end{figure}

Figure\,\ref{fig:observation_vs_theory_CMD} shows the CMD with the observed sample of pulsators overplotted onto the expected distribution, together with the derived instability strip boundaries (red line). 
While the majority of candidate pulsators fall inside the instability strip, a fraction 
of the $\beta\,$Cep stars and a few SPB stars occur beyond the theoretically predicted region.
While this was also found in previous studies \citep[e.g.,][]{Moravveji2016,Fritzewski2025}, 
we quantify the pulsator fraction inside the instability strip by counting the number of observed targets inside the strip and comparing to the full sample of $\beta$\,Cep or SPB stars.
We find that 81\% of the observed $\beta$\,Cep targets and 89\% of the observed SPB targets are in their respective instability strips. Given the deconvolved densities shown in Figures \ref{fig:bcep_deconvolved} and \ref{fig:spb_deconvolved}, we find that the instability strip of the $\beta$ Cep stars covers 90\% of the deconvolved density, and the one of the SPBs covers 92\%.
A notable fraction of the SPB pulsators not in the predicted instability strip are on the brighter and more blue side of the predicted strip. 
This region is covered when considering the quadrupole oscillation mode ($l=2$) that is not present in our presented strip (see Appendix\,\ref{App:istabilty strips}).

The probability densities shown in Fig.\,\ref{fig:observation_vs_theory_CMD} 
%The colour map in Fig.\,\ref{fig:observation_vs_theory_CMD} shows the predicted distribution of pulsators accounting for observational biases. 
%The black circles show the observed pulsators. 
%There are clear 
reveal discrepancies between the predictions and observed stars in the colour-magnitude diagram. This is not surprising and is partially caused by our too simplistic assumption of a uniform mode excitation across the instability strips. We come back to this issue in Sect.\,5.3.

\subsection{Frequency distribution in the CMD}
%----------------------------------------------------

% \begin{figure}
%     \centering
%     \includegraphics[width=\linewidth]{figures/bcep_obs_distrib.png}
%         \caption{Observed distribution of the 865 $\beta$ Cep stars in a colour-magnitude diagram coloured with the main frequency found in the {\it Gaia\/} DR4 light curve.}
%     \label{fig:bcep_obs_distrib_freq}
% \end{figure}

In addition to the location 
%and distribution 
of the pulsators in the CMD, the \textit{Gaia}\,DR4 light curve can be used to determine the dominant mode defined as the mode with the highest observed amplitude \citep{Hey2024, desmedt2026}. 
This can be compared to the dominant mode as predicted by nonadiabatic pulsation theory. 
For this work, we define the theoretically predicted dominant mode as the one with the largest growth rate, that is, the driven mode with the largest imaginary frequency component (in the definition that a driven mode has a positive imaginary frequency).

The dominant frequency in the \textit{Gaia} DR4 light curve and the predicted dominant frequency for the theoretical grid are shown in Fig.\,\ref{fig:dominant_frequency_bCep} for the $\beta$\,Cep pulsators. 
Both the theoretical and observed dominant frequency increase towards higher absolute magnitude $(M_G)$ and more red colour.
This reflects the dependence of the modes on the mean density of the star, as can also be inferred from the violin plot in Fig.\,\ref{fig:bcep_violin_freq}.
Moreover, there is a strong correspondence between the values of the observed \textit{Gaia} DR4 dominant frequency and the predicted dominant frequency in 
Fig.\,\ref{fig:dominant_frequency_bCep} .

\begin{figure}
    \centering
    \includegraphics[width=\linewidth]{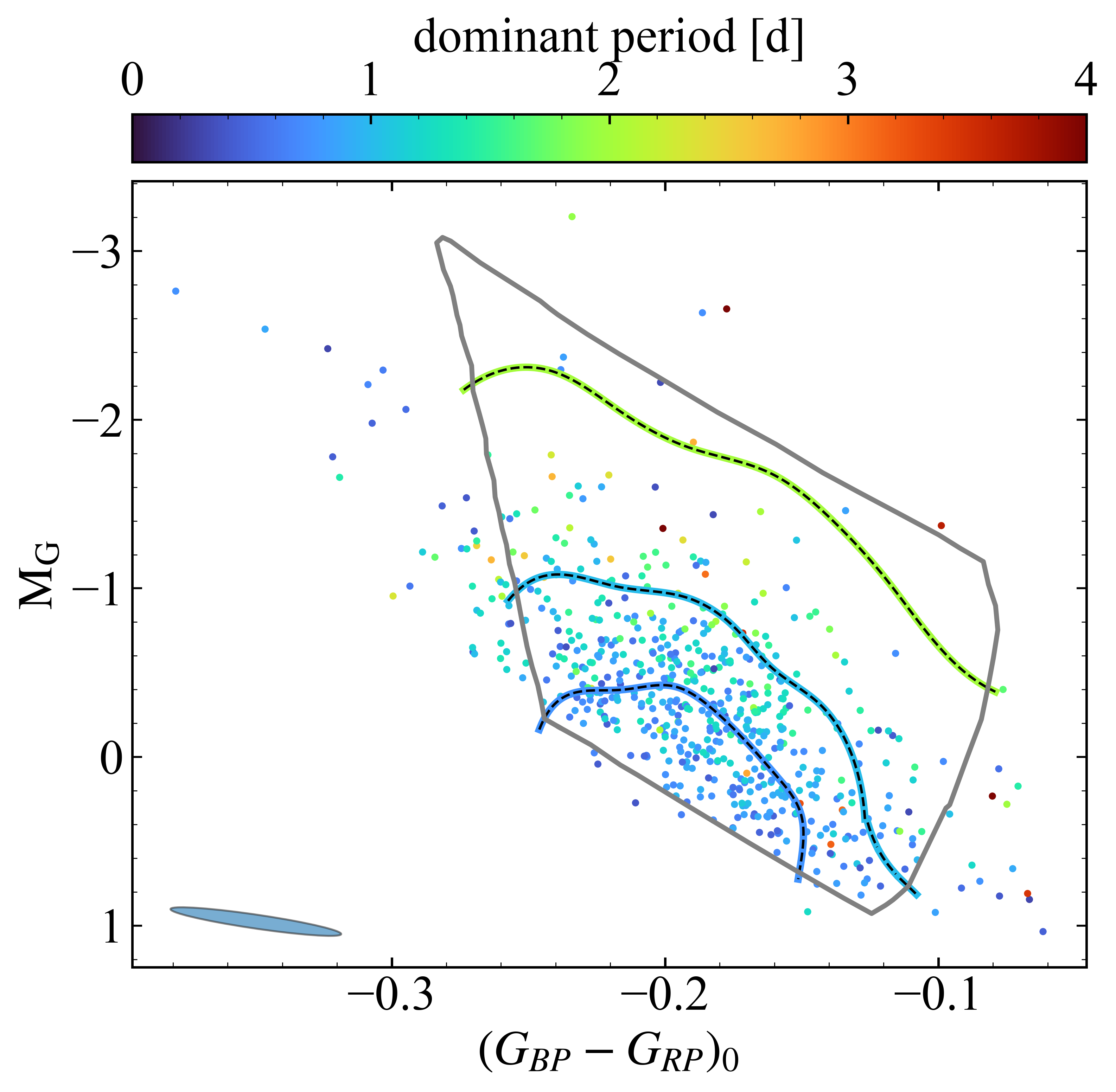}
    \caption{CMD of observed distribution of the 597 SPB stars coloured with the dominant period found in the TESS light curve. We additionally show lines indicating theoretical predictions of the dominant mode period following the same colour scheme (top to bottom: 2\,d, 1\,d, and 0.75\,d). The ellipse in the bottom left corner shows the median error.}
    \label{fig:dominant_frequency_SPB}
\end{figure}

\begin{figure}
    \centering
    \includegraphics[width=\linewidth]{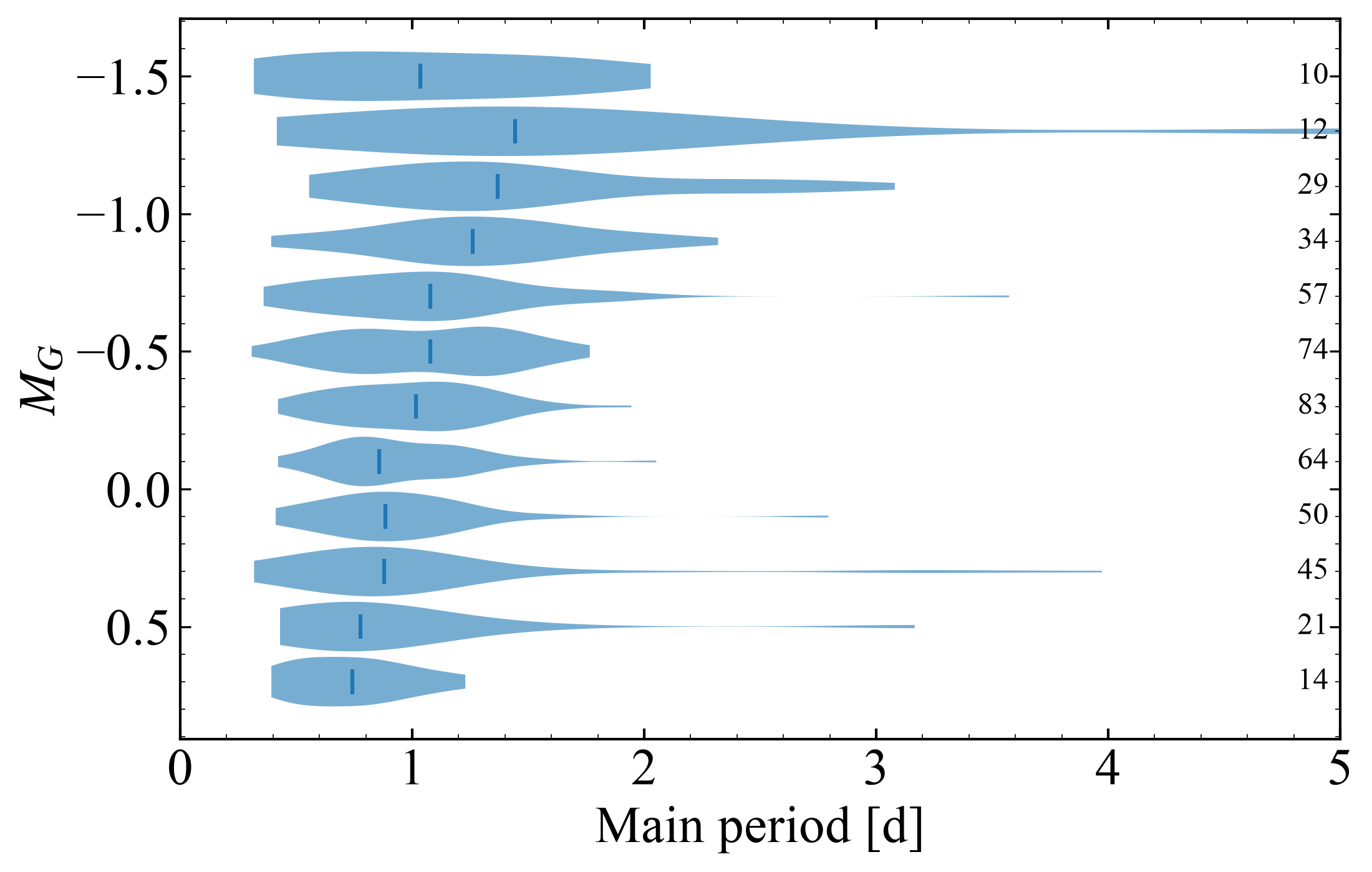}
        \caption{Violin plot of the observed distribution of the dominant (main) mode period in the TESS time series, as a function of bins of the absolute $M_G$ magnitude for the SPB sample.}
    \label{fig:spb_violin_period}
\end{figure}

The dominant mode periods observed for the SPB stars are shown in Fig.\,\ref{fig:dominant_frequency_SPB}.
It is well known that most of these pulsators have prograde modes with periods that 
dominantly scale with their internal rotation \citep{Papics2017,AT2024,Aertsetal2025}. 
The violin plot for the dominant period in the TESS  light curves is shown in Fig.\,\ref{fig:spb_violin_period}. These observations show a longer period for more luminous SPB stars but no outskirts to excessively long periodicities. This result is in agreement with the findings by \citet{desmedt2026} and reflects that the {\it Gaia\/} DR4  sample is mainly composed of modest rotators whose rotational frequency is of similar order as the dominant mode frequency.
The few fastest rotating SPB pulsators known from {\it Kepler\/} photometry and modelled by \citet{pedersen2021} are not or only weakly represented in the {\it Gaia\/} DR4 SPB
sample. This is not surprising as they tend to have much  lower mode amplitudes than slower rotators. The mode gradient in the CMD as predicted in Fig.\,\ref{fig:dominant_frequency_SPB}
is in line with the observed distribution discussed in \citet{desmedt2026}.

% \subsection{Amplitude distribution in the CMD}
% %----------------------------------------------------
% \begin{itemize}
%     \item Mode excitation does not correlate with amplitudes, we can make plots for this or drop this point for now...
% \end{itemize}

\subsection{Mode excitation across the instability strips}
%---------------------------------------------------------
\begin{figure*} 
    \centering 
    \begin{subfigure}{0.49\linewidth} 
        \centering 
        \includegraphics[width=\linewidth]{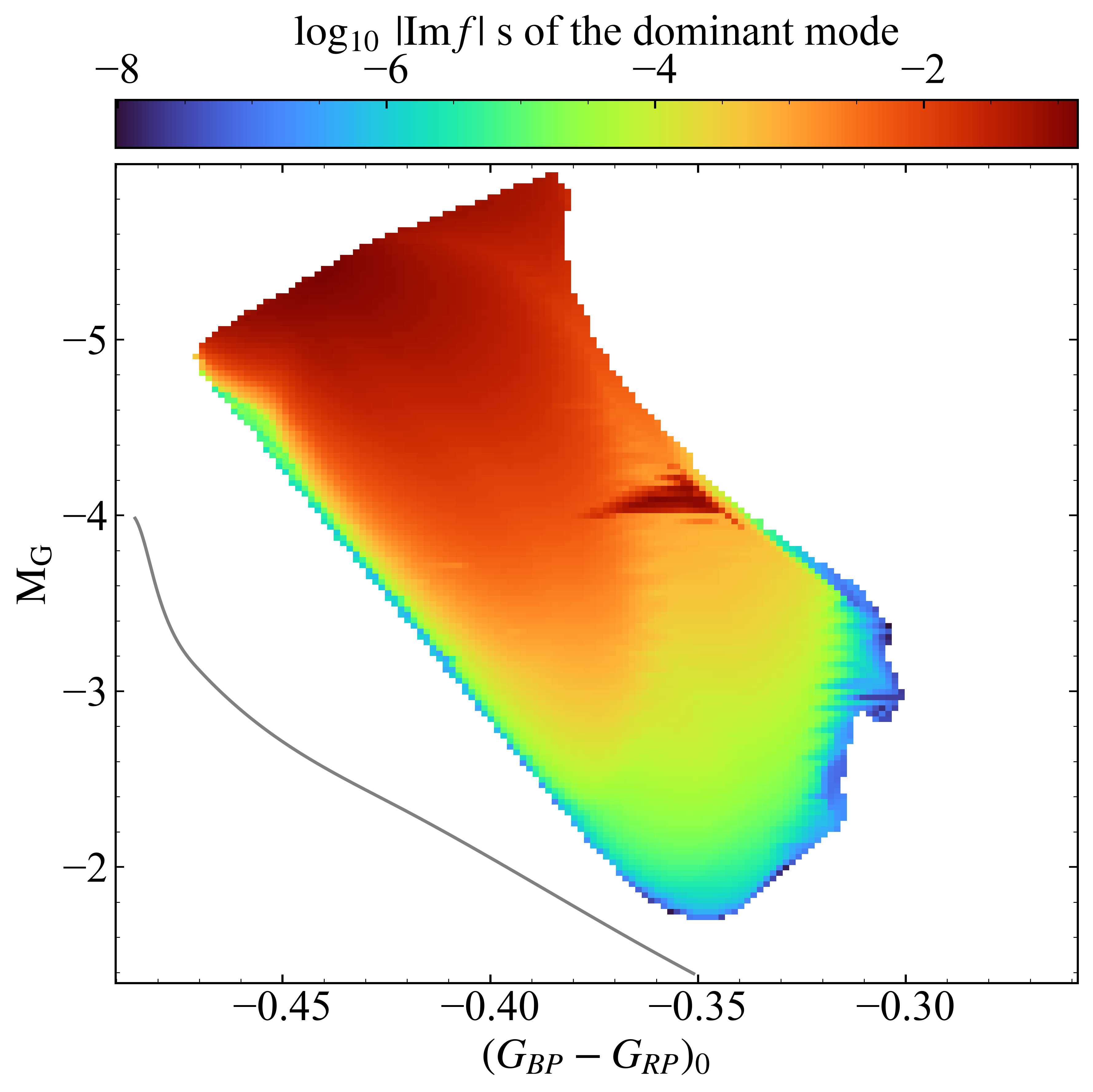} 
    \end{subfigure} 
    \hfill 
    \begin{subfigure}{0.49\linewidth} 
        \centering 
        \includegraphics[width=\linewidth]{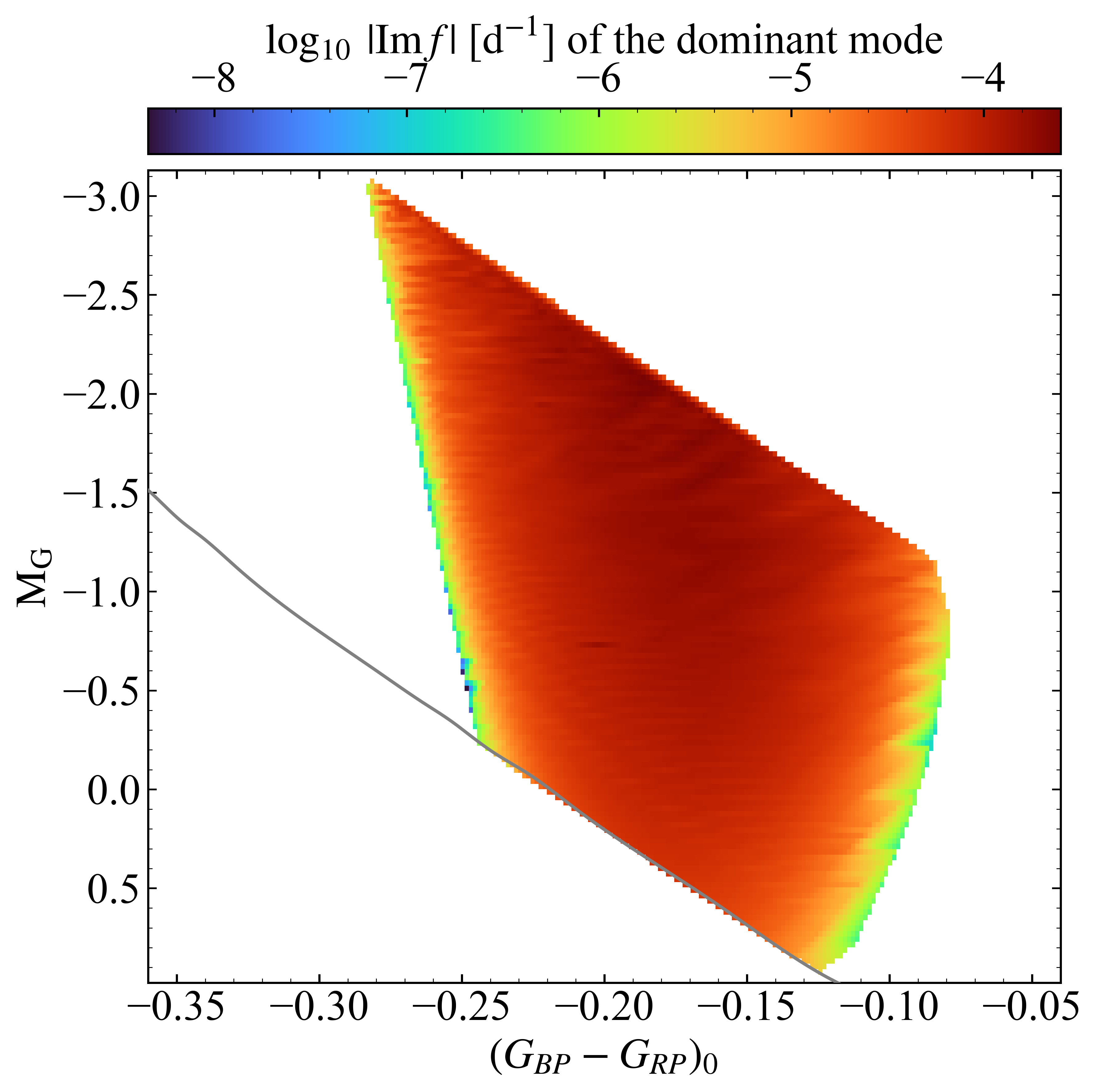} 
    \end{subfigure} 
    \caption{CMD showing the predicted mode growth rates of the dominant mode for the $\beta$\,Cep (left panel) and SPB (right panel) regime. The gray line shows the zero-age main sequence. }
    \label{fig:growth_rates} 
\end{figure*}

In the results above, we assumed that each star with unstable modes is equally likely to be observed as a pulsator, while this is known not to be the case \citep[e.g.,][]{Moravveji2016,Papics2017}. 
While direct mode amplitude predictions are not accessible within the  linear theory of mode excitation, gradients in predicted growth rates can give insights into the distribution of intrinsic amplitudes and pulsation mode fractions, even if they do not include mode visibilities and other observational factors that come into play when interpreting observations 
\citep[see][Chapters 5 and 6]{Aerts2010}. 

We show the growth rates of the dominant driven modes in Fig.\,\ref{fig:growth_rates} for the $\beta$\,Cep regime (left panel) and the SPB regime (right panel).
The growth rates in the $\beta$\,Cep regime show a strong gradient towards more massive stars, with values increasing over 6 orders of magnitude between 7.4\,M$_\odot$ and 25\,M$_\odot$. 
The strong increase is suggestive of a non-uniform pulsator fraction that is not captured in our predictions above and  may explain (part of) the discrepancies between the predicted and observed pulsator distributions discussed in Sect.\,5.1. We note that the sharp increase in growth rate around $(G_{BP}-G_{RP})_0 \approx -0.35$ and $\rm{M}_{\rm{G}} \approx -4$ 
is a consequence of numerical instabilities rather than an accurate representation of the growth rates in that regime. 
The SPB dominant growth rates show a decrease for the youngest stars and also towards the blue and red edges of the instability strip. While these rates are considerably more uniform over the strip, they have to be folded into the non-uniform distribution of the number of modes that get excited along the strip \citep[][Fig.\,1]{Papics2017}. The number of observed modes, and by implication the pulsators with solid mode identification from g\,mode period spacing patterns, are not yet uniformly distributed across the SPB strip in observational studies \citep{Pedersen2022}. 
For this reason, properly defining a good prior to recompute and interpret observed and theoretical distributions along the instability strips must await larger samples of pulsators with sufficiently identified modes. 
%Future detailed analyses of TESS photometry coupled to the {\it Gaia\/} DR4 data offer great potential in this respect.

%%%%%%%%%%%%%%%%%%%%%%%%%%%%%%%%%%%%%%%%%%%%%%%%%%%%%%%%%%%%%
\section{Conclusions}\label{sec:Conclusion}
In this paper, we compared populations of observed $\beta$\,Cep and SPB pulsators from \textit{Gaia\/} DR4 with theoretical predictions of mode excitation. 
We obtained  a sample of 865 $\beta$\,Cep stars starting from the variability catalogue reported by \citet{Gavras2026}. 
The sample of SPB pulsators was composed by \citet{desmedt2026} and relied heavily on TESS light curves as required to interpret the multiperiodic g~modes in these stars.
We estimated the underlying distributions by deconvolving the observed samples from their observational uncertainties propagating into their position in the CMD. 

%We offered theoretical predictions of pulsator densities from nonadiabatic asteroseismic modelling and corrected the obtained distributions for \textit{Gaia} selection biases. While neither the current theoretical density predictions nor the observational samples are optimal yet, we reach the following main conclusions:
We computed theoretical density distributions of pulsators in the CMD based on nonadiabatic pulsation models and accounted for \textit{Gaia\/} selection effects in the resulting distributions. Despite the remaining limitations of both the theoretical predictions and the observational samples, our analysis leads to the following main conclusions:
\begin{enumerate}
    %\item The calculated instability strips capture about 69\% of observed $\beta$\,Cep pulsators and 82\% of the SPB pulsators in the CMD. As shown in Appendix\,\ref{App:istabilty strips}, differences exist between instability strips, depending on the underlying adopted input physics used for the stellar evolution models. The membership fraction is thus dependent on this input physics. Our observational samples presented here start to become sufficiently large to use them in tandem with our density distribution calculations to tune aspects of unknown input physics, notably chemical element and angular momentum transport. 
    \item The calculated instability strips encompass approximately 81\% of the observed $\beta$~Cep pulsators and 89\% of the SPB pulsators in the CMD. As shown in Appendix~\ref{App:istabilty strips}, the locations and extent of these strips depend on the input physics adopted in the stellar models. The inferred membership fractions therefore depend on the physical assumptions underlying the stellar evolution and pulsation calculations. Rotation is particularly relevant to this comparison, since it can modify both the predicted instability domains and the apparent positions of stars in the CMD. The Coriolis force changes the properties and stability of oscillation modes, particularly in the regime of high-order gravity modes \citep{Townsend2005a,Szweczuk2017}. In rapidly rotating stars, gravity darkening also makes the observed colours and magnitudes dependent on the viewing inclination \citep{Georgy2014,Salmon2014}. A consistent treatment of rotation in both the instability calculations and their mapping into the CMD is therefore important when interpreting the membership fractions and the locations of pulsators outside the calculated strips. The size of the observational samples presented here, together with our modelling of their density distributions, provides a basis for systematic comparisons with stellar models adopting different prescriptions for chemical transport and rotation. Such comparisons offer an opportunity to assess how these prescriptions affect the agreement between theoretical and empirical pulsation domains. Combined with independent constraints on chemical abundances and on surface and internal rotation, they could also help to constrain the efficiency of chemical element and angular momentum transport in B-type stars \citep{Aerts2019}.
    \item Within the instability strips, the initial mass function and different evolutionary stages of the pulsators lead to non-uniform distributions. 
    The resulting distributions due to these effects have not yet been taken into account in previous exploitations of the instability mapping. We account for selection biases related to the brightness and spatial distribution of stars. Future upgrades of our methodology should convolve these distributions with sets of more detailed and realistic models of mode excitation, keeping in mind observational properties of pulsation modes in terms of their visibilities and amplitudes. Specific attention should go to increasing the representation of fast rotators among the pulsation samples \citep{AT2024} and to quantify their effect on the observed distributions.
    \item The dominant modes observed in \textit{Gaia}\,DR4 show clear gradients that are qualitatively reproduced by theoretical nonadiabatic mode predictions. This offers great potential to upgrade asteroseismic modelling of B-type stars to population level rather than limiting it to individual or small samples of stars as has been done so far. 
\end{enumerate}
Overall, this study demonstrates the potential of combining the sparsely sampled time-series data from \textit{Gaia} DR4 with theoretical predictions of mode excitation for large samples of pulsators confirmed using high-cadence, high-precision space photometry. A major challenge in extending this framework to detailed asteroseismic modelling of the $\beta$~Cep and SPB stars in our samples is obtaining reliable mode identifications for a sufficient number of modes per star. Continued observations with TESS and the long-duration photometry expected from PLATO \citep{Rauer2025} could help address this challenge by improving frequency measurements and facilitating the identification of patterns in the oscillation spectra. These advances would allow the comparisons of pulsator populations presented here to be complemented by more detailed constraints on stellar structure and internal transport from individual stars.

%Overall, this paper shows the great potential of coupling the sparse time-series data in \textit{Gaia\/} DR4 to asteroseismic model predictions for large samples of pulsators confirmed from  high-cadence high-precision space photometry. The biggest hurdle to upgrade our methodological framework to populations of $\beta\,$Cep and SPB pulsators remains the challenge of achieving proper unambiguous mode identification for a sufficient number of modes per star in our two samples. Both the ongoing TESS mission and the future PLATO mission \citep{Rauer2025} have the potential to improve this bottleneck in the not too distant future.

%%%%%%%%%%%%%%%%%%%%%%%%%%%%%%%%%%%%%%%%%%%%%%%%%%%%%%%%%%%%%%
\begin{acknowledgements}
This work has made use of data from the European Space Agency (ESA) mission
{\it Gaia} (\url{https://www.cosmos.esa.int/gaia}), processed by the {\it Gaia}
Data Processing and Analysis Consortium (DPAC,
\url{https://www.cosmos.esa.int/web/gaia/dpac/consortium}). Funding for the DPAC
has been provided by national institutions, in particular the institutions
participating in the {\it Gaia} Multilateral Agreement.
JV acknowledges support from the Research Foundation Flanders (FWO) under grant agreement
N$^\circ$11AN627N (PhD Fellowship).
JV, CA, PH, and MV acknowledge financial support from the European Research Council (ERC) under the Horizon Europe programme (Synergy Grant agreement N°101071505: 4D-STAR). While partially funded by the European Union, views and opinions expressed are however those of the author(s) only and do not necessarily reflect those of the European Union or the European Research Council. Neither the European Union nor the granting authority can be held responsible for them. 
CA and LF acknowledge financial support from the Flemish Government under the long-term structural Methusalem funding program by means of the project SOUL: Stellar evOlution in fUll gLory, grant METH/24/012 at KU Leuven. 
JDR, PH, and CA are supported by the BELgian federal Science Policy Office (BELSPO) through PRODEX grants for {\it Gaia}.  
CA and PH received funding from the Research Foundation Flanders (FWO) under grant G051626N. NS acknowledges support from the Israel Science Foundation (grant number 2312/24) and from the Pazy foundation (grant number 216312).

\end{acknowledgements}

% Please note that we have included the references below in
% order to compile the document, but we ask you to:

\bibliographystyle{aa} 
\bibliography{references}

\begin{appendix}
\nolinenumbers
\section{Location in the CMD}\label{App:CMD-location}
%-----------------------------------

The selection of our sample stars is partly based on their location in the colour-magnitude (CM) diagram. To determine these locations we first computed the dereddened colour $(\bp - \rp)_0$ with
\begin{equation}
\label{eq:bp_min_rp_definition}
(\bp - \rp)_0 = (\bp - \rp) - \ebpminrp\, ,    
\end{equation}
where \ebpminrp is the reddening of the $\bp-\rp$ colour. The absolute magnitude $M_G$ was calculated with
\begin{equation}
\label{eq:MG_definition}
M_G = G - 5 \log_{10} d + 5 - A_G\, ,
\end{equation}
where $G$ is apparent magnitude, $d$ is the distance, and $A_G$ is the extinction in the \gaia G passband. The relevant quantities in the \gaia DR4 archive are listed in Table \ref{tab:gaia_dr4_quantities}, where we used the quantities of the ESP-HS pipeline dedicated to hot stars wherever possible.

To compute the error bars we first remark that
\begin{equation}
{\rm Var}[(\bp - \rp)_0] = {\rm Var}[\bp] + {\rm Var}[\rp] + {\rm Var}[\ebpminrp]\, .
\end{equation}
The uncertainties on $G_{BP}$ and $G_{RP}$ are not given directly but can be derived from their relation to the flux, e.g.:
\begin{equation}
G_{BP} = C_{\rm BP} - 2.5\ \log_{10} F_{BP}\, ,
\end{equation}
which leads to 
\begin{equation}
{\rm Var}[\bp] = \left(\frac{2.5}{\ln 10} \ \frac{\sigma_{F_{\rm BP}}}{F_{\rm BP}}\right)^2 .
\end{equation}
The reciprocal of the relative flux uncertainty is available as  \texttt{phot\_bp\_mean\_flux\_over\_error}
in the table \texttt{gaia\_source}. For the uncertainty on the reddening we used \texttt{ebpminrp\_esphs\_uncertainty} in the table \texttt{ap\_hot}. 

The uncertainty of the absolute G magnitude starts from 
\begin{equation}
{\rm Var}[M_G] = {\rm Var}[G] + {\rm Var}[A_G] + \left(\frac{5}{\ln 10}\ \frac{\sigma_d}{d} \right)^2 .
\end{equation}
The uncertainty on the apparent magnitude G can be computed as outlined above. The one of $A_G$ was taken from \texttt{ag\_esphs\_uncertainty} in the table \texttt{ap\_hot} and the uncertainty of $d$ is approximated with
\begin{equation}
\sigma_{d} \approx \frac{d^{(84)} - d^{(16)}}{2}\, ,
\end{equation}
where $d^{(16)}$ and $d^{(84)}$ are the $16^{\rm th}$ resp.~ $84^{\rm th}$ quantiles of the estimated distribution.

The correlation between $M_G$ and $(\bp-\rp)_0$ is dominated by the correlation between $A_G$ and $E_{\rm BP-RP}$. From Eqs.(\ref{eq:bp_min_rp_definition})-(\ref{eq:MG_definition}), we therefore derive that
\begin{align}
    {\rm Cov}[M_G, (\bp-\rp)_0] & = Cov[A_G, E_{\rm BP-RP}] \nonumber \\ & = \rho\ \sigma_{A_G} \sigma_{E_{\rm BP-RP}}
\end{align}
In \gaia DR4, ESP-HS fits the extinction $A_0$ together with the extinction-law parameter $R_0$, 
and derives both $A_G$ and $E_{\rm BP-RP}$ from them with the extinction curve of 
\citet{Gordon2023} \citep[][Sects.~2.1.2 and 3.4]{Creevey2026}. 
Both published uncertainties are obtained by propagating the uncertainty of $A_0$ alone 
\citep[][Sect.~16.3.7.5]{GaiaDR4doc}, so that the errors on $A_G$ and $E_{\rm BP-RP}$ 
are expected to be highly correlated. No covariance is given in the archive, and therefore \textit{assumed} $\rho=0.9$.

\label{sec:gaia_dr4_quantities}
\begin{table*}
\caption{Gaia DR4 quantities used and their corresponding archive columns.}
\label{tab:gaia_dr4_quantities}
\centering
\renewcommand{\arraystretch}{1.3} % default is 1.0
\begin{tabular}{lll}
\hline \hline
Quantity & Table & Column name \\
\hline
$\varpi$                   & \texttt{gaia\_source} & \texttt{parallax} \\
$\sigma_{\varpi}$          & \texttt{gaia\_source} & \texttt{parallax\_error} \\
$G$                        & \texttt{gaia\_source} & \texttt{phot\_g\_mean\_mag} \\
$\bp$                      & \texttt{gaia\_source} & \texttt{phot\_bp\_mean\_mag} \\
$\rp$                      & \texttt{gaia\_source} & \texttt{phot\_rp\_mean\_mag} \\
$F_G/\sigma_{F_G}$         & \texttt{gaia\_source} & \texttt{phot\_g\_mean\_flux\_over\_error} \\
$F_{\rm BP}/\sigma_{F_{\rm BP}}$
                           & \texttt{gaia\_source} & \texttt{phot\_bp\_mean\_flux\_over\_error} \\
$F_{\rm RP}/\sigma_{F_{\rm RP}}$
                           & \texttt{gaia\_source} & \texttt{phot\_rp\_mean\_flux\_over\_error} \\
$d$                        & \texttt{ap\_xp}       & \texttt{distance\_gspphot} \\
$d^{(16)}$                 & \texttt{ap\_xp}       & \texttt{distance\_gspphot\_lower} \\
$d^{(84)}$                 & \texttt{ap\_xp}       & \texttt{distance\_gspphot\_upper} \\
$\ag$                      & \texttt{ap\_hot}      & \texttt{ag\_esphs} \\
$\sigma_{\ag}$             & \texttt{ap\_hot}      & \texttt{ag\_esphs\_uncertainty} \\
$\ebpminrp$                & \texttt{ap\_hot}      & \texttt{ebpminrp\_esphs} \\
$\sigma_{\ebpminrp}$       & \texttt{ap\_hot}      & \texttt{ebpminrp\_esphs\_uncertainty} \\

\hline
\end{tabular}
\end{table*}
\section{Details on the GP prior}
%-----------------------------------
\label{appendix:GPprior}
For the mean function of the GP we took 
\begin{equation}
  \mu(\bt) = -\frac{1}{2} \left[\left(\frac{t_x}{\tau_1}\right)^2+\left(\frac{t_y}{\tau_2}\right)^2\right].
\end{equation}
with fit parameters $\tau_1$ and $\tau_2$, which aims to let the density fall off away from the observed cloud of points. For the covariance function we took the common Mat\'ern-5/2 kernel:
\begin{equation}
  k(r) = a^2 \ \Big(1+\sqrt5\,r+\tfrac53 r^2\Big)e^{-\sqrt5\,r}
\end{equation}
where $a$ is the amplitude and $r^2 = (\bt_1 - \bt_2)^t \Lambda^{-2} (\bt_1 - \bt_2)$ with $\Lambda = {\rm diag}(\lambda_1, \lambda_2)$ a scaling matrix. We introduced a rotation matrix $\bR_{\theta}$ so that
\begin{equation}
r^2 = (\bt_1 - \bt_2)^t \ \bR_{\theta}^t \ \Lambda^{-2} \ \bR_{\theta} \ (\bt_1 - \bt_2)
\end{equation}
at the expense of an extra fit parameter $\theta$. The reason is that for both the SPBs and the $\beta$ Cep stars, the observed cloud of points forms a sequence that is tilted w.r.t.~the main axis. The rotation matrix allows the prior to choose a short $\lambda_1$ to model the more sharp rise and fall of the density along the sequence, and a higher $\lambda_2$ for the smoother density variation across the sequence. Not introducing the rotation would imply that both scales would need to be short to model the sequence.

We sampled the GP prior with 
\begin{equation}
  \tilde{\bm g} = \bmu + L(\theta,\lambda_1,\lambda_2)\cdot \by
  \label{eq:chol}
\end{equation}
where $L$ is the Cholesky factor of the covariance matrix $K$ determined by the covariance function $k(\cdot, \cdot)$: $K=LL^t$, and where $\by$ are the latent variables that are sampled from a standardized Normal distribution: $\by\sim\mathcal{N}(\bzero,\bI)$. 

For the hyperparameters, we took the following priors:
\begin{align}
a & \sim \mathrm{HalfNormal}(3), \\
\tau_1, \tau_2 & \sim \mathrm{LogNormal}(\ln2,\,0.5), \\
\theta & \sim \mathcal{U}(0, \pi/2) \\
\lambda_1, \lambda_2 & \sim \mathrm{LogNormal}(\ln0.5,\,0.7) .
\end{align}

The joint posterior is then the likelihood multiplied by the prior:
\begin{equation}
  p(\by,\bpsi\mid\mathcal D) \propto 
  L(\bw\mid\mathcal{D}) \cdot 
  \left(\prod_{m=1}^{M}\frac{e^{-y_m^2/2}}{\sqrt{2\pi}}\right) \cdot 
  P(\bpsi),
  \label{eq:jointpost}
\end{equation}

So, to summarize: the MCMC sampler sampled the latent variables $\by$ and the hyperparameters $\bpsi = \{a, \tau_1, \tau_2, \theta, \lambda_1, \lambda_2\}$ to obtain a function $\tilde{g}$ using Eq.~(\ref{eq:chol}), then applied the softmax function 
Eq.\,\eqref{eq:weights_softmax} to obtain the weights, which were then used to obtain a density $f$ in the CM-diagram using Eq.\,\eqref{eq:f_mid_psi_y}.

\section{Stellar tracks and pulsation instability}\label{App:istabilty strips}
\begin{figure*}[ht!]
    \centering
    \includegraphics[width=\linewidth]{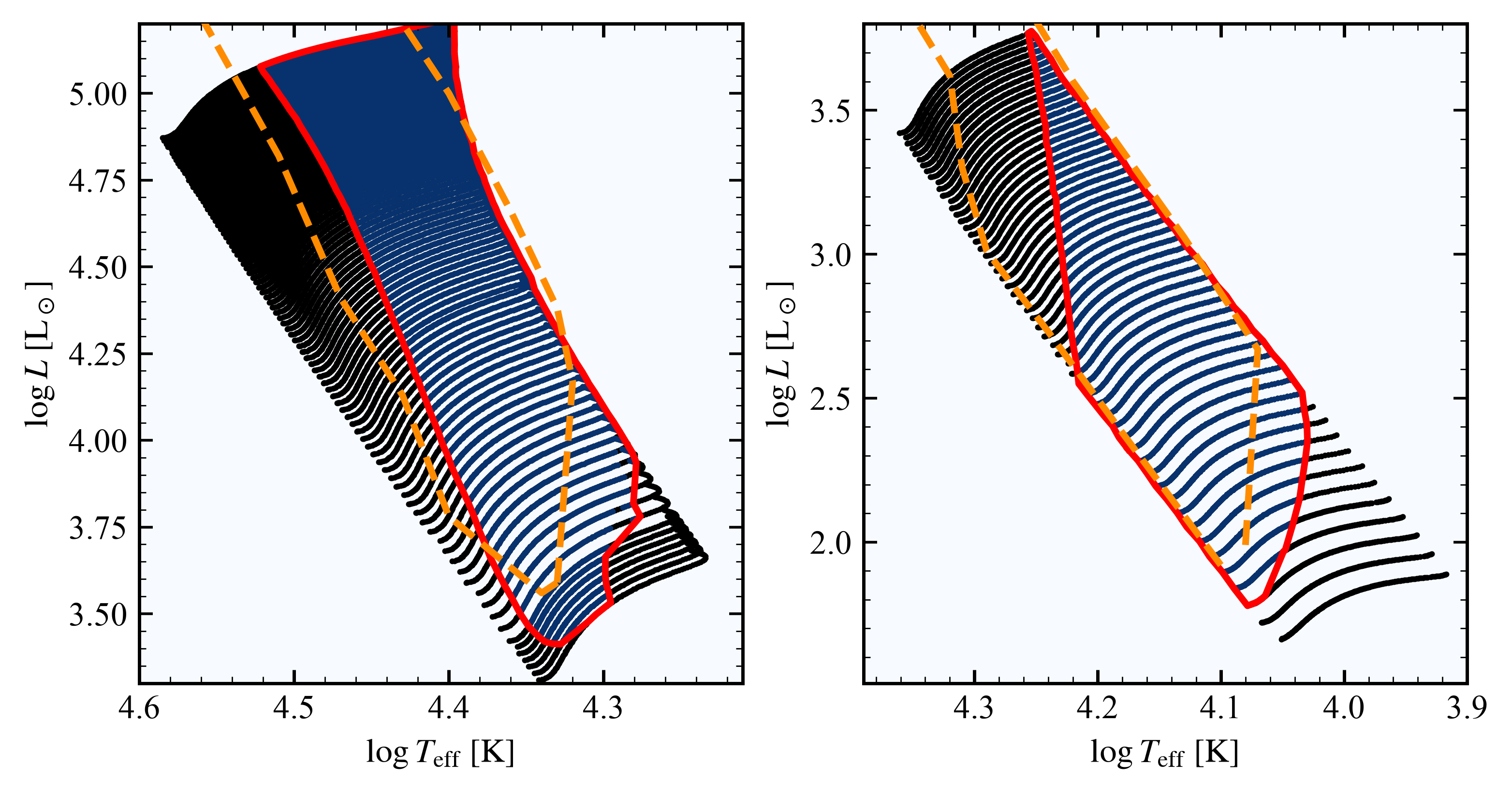}
    \caption{Theoretical HRD showing the stellar tracks with the pulsating models indicated in blue. The corresponding instability strip is shown in red. The left panel shows the $\beta$\,Cep regime and the right panel the SPB regime. The orange dashed line shows the instability strip from \citet{Burssens2020} with $\rm{Z} = 0.014$ and an exponential core overshoot ($f_{\rm ov} = 0.02$) as comparison.}
    \label{fig:IS_logT_logL}
\end{figure*}

Determining stellar tracks and their asteroseismic stability is strongly dependent on the physics included in both the stellar evolution and asteroseismic models. 
Fig.\,\ref{fig:IS_logT_logL} shows the stellar tracks calculated with CL\'ES \citep{Scuflaire2008a} for this work in a theoretical Hertzsprung-Russell diagram (HRD).
The stability of the models was determined with the nonadiabatic oscillation code MAD \citep{Dupret2001, Dupret2002} for zonal $(m=0)$ radial ($l=0$) and dipole ($l=1$) modes for the $\beta$\,Cep regime and zonal dipole modes for the SPB regime. 
The models with at least one driven oscillation mode are denoted in blue. 
The theoretical instability strip is determined as the surface covered by the pulsating models in the HRD (red line). 

In addition to the determined instability strip, we plot the instability strip as determined by \citet{Burssens2020}. 
The differences between the strips are a reflection of the different physical parameters and assumptions of the underlying models and reflect the different theoretical uncertainties on the extent of the instability strips in the HRD.
The difference in the SPB instability strip is dominated by the $l=2$ mode that is  not included in this work, but that is considered in the instability strip of  \citet{Burssens2020}.
Other differences between the two models that can drive differences in the instability strip are the different metallicity, different opacity tables, and different mixing during the evolution.

\section{Predicted distribution}\label{App:predicted distribution}
%-------------------------------

\noindent If $P(\mg, C, \tau, M \mid s=1)$ is the probability density to have a star with mass $M$ and age $\tau$ observed in a CMD with absolute magnitude $\mg$ and colour $C = \bp-\rp$, then the population density we observe in the CMD is a sum over all possible masses and ages:
\begin{equation}
\label{eq:P_mg_c_s1}
P(\mg, C \mid s=1) = \iint P(\mg, C, \tau, M \mid s=1) \ d\tau\, dM.
\end{equation}
Here we used the boolean variable $s=1$ to indicate whether a star is actually observed $(s=1)$ or not $(s=0)$. Using the chain rule, the integrand can be expanded as
\begin{equation}
    \label{eq:P_mg_col_tau_M}
    P(\mg, C, \tau, M \mid s=1) = P(\mg, C \mid \tau, M) \cdot P(\tau, M \mid s=1).
\end{equation}
Using the  theoretical grid of stellar evolution tracks described in Section \ref{sec:TheoreticalIS}, we created the functions $\mg = f(\tau, M)$ and $C = g(\tau, M)$ by spline interpolation, which locate the star in the CMD given its mass $M$ and evolutionary state $\tau$. The first factor in Eq.~(\ref{eq:P_mg_col_tau_M}) is then simply:
\begin{equation}
\label{eq:delta}
P(\mg, C \mid \tau, M) = \delta\big(\mg - f(\tau, M)\big)\cdot \delta\big(C - g(\tau, M)\big).
\end{equation}
For the sake of simplicity, we ignored here variations in metallicity, convective overshoot, and rotation.

Combining Eqs.~(\ref{eq:P_mg_c_s1})-(\ref{eq:delta}) gives
\begin{equation}
\label{eq:cmd}
\begin{split}
P(\mg, C \mid s=1) = \iint &\delta\big(\mg - f(\tau, M)\big)\ \delta\big(C - g(\tau, M)\big) \\ & P(\tau, M \mid s=1)\ d\tau\, dM
\end{split}
\end{equation}
Many effects can impact the conditional prior $P(\tau, M \mid s=1)$.
Brighter stars can be observed at larger distances, leading to a bias favouring more massive stars on the main sequence. 
In addition, extinction from dust sets the outer limit of observable targets. 
If the extinction is overestimated, stars are artificially moved to the bluer regime. 
In what follows we aim to take into account the brightness limit of our sample, as well as the dependence on the extinction.
We first rewrite $P(\tau, M\mid s=1)$ using Bayes' law:
\begin{equation}
\label{eq:P_tau_M_s1}
P(\tau, M\mid s=1) = \frac{\displaystyle P(s=1\mid \tau, M)\,P(\tau, M)}{\displaystyle \iint P(s=1\mid \tau, M)\,P(\tau, M) d\tau dM}.
\end{equation}
The prior $P(\tau, M)$ describes the population of the Milky Way, irrespective of whether the stars are observed. We assume a Salpeter IMF, $P(M) \propto M^{-\alpha}$ with $\alpha = 2.35$, and a constant star formation rate. This means that stars of all masses have been forming at a constant rate, but only the ones with $\tau < \tau_{\rm span}(M)$, the total life span of a star with mass $M$, are still alive. This leads to
\begin{equation}
\label{eq:prior}
P(\tau,M) =
\begin{cases}
M^{-\alpha}/Z, & 0 \le \tau < \tau_{\rm span}(M) \ \text{and} \ M_{\rm min} \le M \le M_{\rm max},\\[4pt]
0, & \text{otherwise},
\end{cases}
\end{equation}
with normalisation factor
\begin{equation}
\label{eq:Z}
Z = \int\limits_{M_{\rm min}}^{M_{\rm max}} \int\limits_0^{\tau_{\rm span}(M)} M^{-\alpha}\, d\tau\, dM =\int\limits_{M_{\rm min}}^{M_{\rm max}}  M^{-\alpha}\, \tau_{\rm span}(M) \ dM.
\end{equation}

The probability $P(s=1\mid \tau, M)$ that a star with mass $M$ and age $\tau$ is included in the observed sample depends on its spatial position $\bx$ in the Milky Way. Making the simplifying assumption that the position of a star is independent of its mass and age (thus ignoring spiral arms and OB associations), $P(\bx \mid \tau, M) = P(\bx)$, 
\begin{equation}
\label{eq:P_s1_M_tau}
P(s=1\mid \tau, M) = \int P(s=1\mid \tau, M, \bx)\,P(\bx)\,d^3x.
\end{equation}

To get the probability density $P(\bx)$, we describe the position $\bx$ of a star by its present-day position vector in a Galactocentric Cartesian frame (in kpc), with the origin at the Galactic centre, the $z$-axis perpendicular to the Galactic plane towards the north Galactic pole, and the Sun at $\bx_\odot = (R_0, 0, z_0) = (8.2, 0, 0.02)$ kpc. The heliocentric distance of the star is $d = |\bx - \bx_\odot|$.
For the spatial distribution of B stars we take an exponential disc
\begin{equation}
\label{eq:nstar}
n_*(\bx) \propto e^{-R/h_R} \ e^{-|z|/h_z},
\end{equation}
with $R = \sqrt{x^2+y^2} \le R_{\max} = 15$ kpc, $h_R = 2.6$ kpc (the scale length of the stellar thin disc, e.g. \citet{Bland-Hawthorn2016B}) and $h_z = 0.05$ kpc \citep[the scale height of OB stars is of the order of 30--60 pc, e.g.][]{Reed2000}. The probability density to find a star at position $\bx$ then becomes
\begin{equation}
\label{eq:Px}
P(\bx) = \frac{\displaystyle n_*(\bx)}{\displaystyle\int n_*(\bx')\, d^3x'},
\end{equation}
which is one factor of the integrand in Eq.~(\ref{eq:P_s1_M_tau}). 

The factor $P(s=1\mid \tau, M, \bx)$ incorporates the observational selections we made on the measured apparent magnitude $G$ and the measured parallax $\hat\varpi$, so we marginalise over the possible values of $G$ and $\hat{\varpi}$ that \gaia can observe:
\begin{equation}
P(s=1 \mid \tau, M, \bx) = \iint P(s=1, G, \hat\varpi \mid \tau, M, \bx)\ dG\, d\hat\varpi.
\end{equation}
The integrand can be written as the product
\begin{equation}
\label{eq:s1_G_parallax_mid_tau_M_x}
\begin{split}
P(s=1, G, \hat\varpi \mid \tau, M, \bx) & = P(s=1 \mid G, \hat\varpi, \tau, M, \bx) \\ & \ \ \ \cdot P(G, \hat\varpi \mid \tau, M, \bx)
\end{split}
\end{equation}
For the first factor, since the sample is defined by cuts on the catalogue values only, the selection no longer depends on the true mass, age or position of the star once $G$ and $\hat\varpi$ are known:
\begin{align}
P(s=1 \mid G, \hat\varpi, \tau, M, \bx) & = P(s=1 \mid G, \hat\varpi) \\
& = \Theta(13 - G)\cdot 
\Theta(\hat{\varpi}/\sigma_{\varpi} - 5)
\end{align}
where $\Theta$ is the Heaviside step function, imposing that stars should be brighter than G=13, and have a  parallax with S/N of at least 5.

The second factor in Eq.~(\ref{eq:s1_G_parallax_mid_tau_M_x}) is the measurement model. Assuming independent Gaussian errors on $G$ and $\hat\varpi$:
\begin{equation}
\label{eq:meas}
\begin{split}
P(G, \hat\varpi \mid \tau, M, \bx) &= \mathcal{N}\big(G;\ G_{\rm true},\ \sigma_G^2\big)\\
                & \cdot \mathcal{N}\big(\hat\varpi;\ \varpi_{\rm true} + \varpi_{\rm zp},\ \sigma_\varpi^2(G_{\rm true})\big)
\end{split}
\end{equation}
Here $\mathcal{N}(y;\,m,\,\sigma^2)$ is the normal density of $y$ with mean $m$ and variance $\sigma^2$, $\sigma_G$ is the uncertainty on the mean $G$ magnitude ($\lesssim 0.01$ mag at $G \le 13$), $\sigma_\varpi(G)$ is the parallax uncertainty as a function of magnitude, and $\varpi_{\rm zp}$ is the parallax zero-point \citep[$\approx -0.046$ mas;][]{Hernandez2026}.
The true parallax and the true apparent magnitude follow from the position of the star:
\begin{equation}
\label{eq:varpi_true}
\varpi_{\rm true}(\bx) = \frac{1}{d} \qquad (\varpi \text{ in mas}, \ d \text{ in kpc}),
\end{equation}
\begin{equation}
\label{eq:G_true}
G_{\rm true}(\tau, M,\bx) = f(\tau, M) + 5\log_{10}\!\left(\frac{d}{10\ \mathrm{pc}}\right) + \ag(\bx),
\end{equation}
where $\ag(\bx)$ is the extinction in the $G$ band, integrated along the line of sight from $\bx_\odot$ to $\bx$.

\paragraph{Extinction model.} For $\ag(\bx)$ we use a smooth dust disc with the same functional form as the stellar disc of Eq.~(\ref{eq:nstar}): the extinction per unit path length decreases exponentially with the Galactocentric radius and with the height above the Galactic plane,
\begin{equation}
\label{eq:dust}
\alpha_G(\bx) = a_G\ e^{-(R - R_0)/h_{R,d}}\ e^{-|z|/h_d}
\end{equation}
where $a_G$ is the extinction in the $G$ band per kpc in the Galactic plane at the radius of the Sun [mag/kpc], $h_{R,d}$ the radial scale length and $h_d$ the scale height of the dust. A point on the line of sight at path length $s$ from the Sun is
\begin{equation}
\label{eq:los}
\bx(s) = \bx_\odot + s\,\frac{\bx - \bx_\odot}{d}, \qquad 0 \le s \le d
\end{equation}
so that its height is $z(s) = z_0 + s\sin b$, with $\sin b = (z - z_0)/d$ the sine of the Galactic latitude of the star, and its Galactocentric radius is $R(s) = \sqrt{x(s)^2 + y(s)^2}$. The extinction is the integral along the line of sight:
\begin{equation}
\label{eq:AG}
\ag(\bx) = \int_0^d \alpha_G\big(\bx(s)\big)\, ds = a_G \int_0^d e^{-(R(s) - R_0)/h_{R,d}}\ e^{-|z_0 + s\sin b|/h_d}\, ds
\end{equation}
Because of the radial factor this integral has no closed form, and we evaluate it with Gauss--Legendre quadrature.

The radial gradient matters here: with $h_{R,d} = h_R = 2.6$ kpc, the extinction towards a star at 3 kpc in the Galactic plane is about 1.9 times larger towards the Galactic centre, and about 0.6 times as large towards the anticentre, as without gradient. Since luminous stars are seen out to large distances, most of which lie towards the inner Galaxy, the gradient reduces $P(s=1 \mid \tau, M)$ of the most luminous stars ($\mg \approx -5$) by a factor of 2--3, while the faint stars ($\mg \gtrsim 0$) are hardly affected.

For the dust scale height we take $h_d \approx 0.1$--$0.13$ kpc \citep[e.g.][]{Drimmerl2001, Marshall2006}, and the average extinction in the plane near the Sun is of the order of $a_G \approx 1$--$2$ mag/kpc. For the radial scale length we start from the value of the stellar disc, $h_{R,d} = h_R$, assuming that dust and young stars trace the same interstellar medium. We adopted $a_G = 1.0$ mag/kpc, $h_d = 0.1$ kpc, $h_{R,d} = 2.6$ kpc. 

\paragraph{Parallax uncertainty model.}
The measurement model in Eq.~\ref{eq:meas} depends on the expected uncertainty $\sigma_\varpi(G)$ of the parallax given the magnitude $G$ of the star. To derive this we use the median \texttt{parallax\_error} of our own
Gaia DR4 sample ($\beta$\,Cep and SPB stars together) in bins of $G$, with bin
edges at $G = 4.5, 6, 8, 9, 10, 11, 12$ and 13; bins with fewer than five
stars are discarded. Between the bins we interpolate linearly in $G$, and for
stars brighter than the brightest bin we adopt the value of that bin. The
medians decrease from about 13\,$\mu$as at $G\approx7.6$ to 7\,$\mu$as at
$G\approx12.5$. Fainter than the last bin we extrapolate with the functional
form of the Gaia science-performance predictions,
\begin{equation}
  \label{eq:sigma_varpi}
  \sigma_\varpi(G) \propto \sqrt{c_0 + c_1 u + c_2 u^2},
  \end{equation}
with
\begin{equation}
  u = \max\!\left(10^{0.4(13-15)},\, 10^{0.4(G-15)}\right),
\end{equation}
with $c_0 = 100$ $\mu$as$^2$, $c_1 = 600$ $\mu$as$^2$ and $c_2 = 25\,\mu{\rm as}^2$, which reproduce
the median Gaia DR3 uncertainties to within about 30\% \citep{Lindegren2021},
scaled such that it joins the last bin continuously. Because the formal uncertainties are
underestimated, we use the external uncertainty
$\sqrt{k^2\sigma_\varpi^2+\sigma_s^2}$ with $k = 1.2$ and
$\sigma_s = 10\,\mu$as \citep{MaizApellaniz2021}. The dependence of
$\sigma_\varpi$ on the position on the sky (through the scanning law) is
ignored.

\end{appendix}
\end{document}